\documentclass[letterpaper]{article} 

\usepackage[ccby]{aaai2027}  
\usepackage[hyphens]{url}  
\usepackage{graphicx} 
\usepackage{natbib}  
\usepackage{caption} 
\usepackage{algorithm}
\usepackage{algorithmic}

\usepackage{newfloat}
\usepackage{listings}
\DeclareCaptionStyle{ruled}{labelfont=normalfont,labelsep=colon,strut=off} 
\floatstyle{ruled}
\newfloat{listing}{tb}{lst}{}
\floatname{listing}{Listing}

\usepackage{booktabs}

\usepackage{xspace}
\usepackage{xcolor}
\usepackage{fvextra}
\usepackage{amsmath}
\usepackage{bbding}

\makeatletter
\def\PYG@reset{\let\PYG@it=\relax \let\PYG@bf=\relax%
    \let\PYG@ul=\relax \let\PYG@tc=\relax%
    \let\PYG@bc=\relax \let\PYG@ff=\relax}
\def\PYG@tok#1{\csname PYG@tok@#1\endcsname}
\def\PYG@toks#1+{\ifx\relax#1\empty\else%
    \PYG@tok{#1}\expandafter\PYG@toks\fi}
\def\PYG@do#1{\PYG@bc{\PYG@tc{\PYG@ul{%
    \PYG@it{\PYG@bf{\PYG@ff{#1}}}}}}}
\def\PYG#1#2{\PYG@reset\PYG@toks#1+\relax+\PYG@do{#2}}

\@namedef{PYG@tok@w}{\def\PYG@tc##1{\textcolor[rgb]{0.73,0.73,0.73}{##1}}}
\@namedef{PYG@tok@c}{\let\PYG@it=\textit\def\PYG@tc##1{\textcolor[rgb]{0.24,0.48,0.48}{##1}}}
\@namedef{PYG@tok@cp}{\def\PYG@tc##1{\textcolor[rgb]{0.61,0.40,0.00}{##1}}}
\@namedef{PYG@tok@k}{\let\PYG@bf=\textbf\def\PYG@tc##1{\textcolor[rgb]{0.00,0.50,0.00}{##1}}}
\@namedef{PYG@tok@kp}{\def\PYG@tc##1{\textcolor[rgb]{0.00,0.50,0.00}{##1}}}
\@namedef{PYG@tok@kt}{\def\PYG@tc##1{\textcolor[rgb]{0.69,0.00,0.25}{##1}}}
\@namedef{PYG@tok@o}{\def\PYG@tc##1{\textcolor[rgb]{0.40,0.40,0.40}{##1}}}
\@namedef{PYG@tok@ow}{\let\PYG@bf=\textbf\def\PYG@tc##1{\textcolor[rgb]{0.67,0.13,1.00}{##1}}}
\@namedef{PYG@tok@nb}{\def\PYG@tc##1{\textcolor[rgb]{0.00,0.50,0.00}{##1}}}
\@namedef{PYG@tok@nf}{\def\PYG@tc##1{\textcolor[rgb]{0.00,0.00,1.00}{##1}}}
\@namedef{PYG@tok@nc}{\let\PYG@bf=\textbf\def\PYG@tc##1{\textcolor[rgb]{0.00,0.00,1.00}{##1}}}
\@namedef{PYG@tok@nn}{\let\PYG@bf=\textbf\def\PYG@tc##1{\textcolor[rgb]{0.00,0.00,1.00}{##1}}}
\@namedef{PYG@tok@ne}{\let\PYG@bf=\textbf\def\PYG@tc##1{\textcolor[rgb]{0.80,0.25,0.22}{##1}}}
\@namedef{PYG@tok@nv}{\def\PYG@tc##1{\textcolor[rgb]{0.10,0.09,0.49}{##1}}}
\@namedef{PYG@tok@no}{\def\PYG@tc##1{\textcolor[rgb]{0.53,0.00,0.00}{##1}}}
\@namedef{PYG@tok@nl}{\def\PYG@tc##1{\textcolor[rgb]{0.46,0.46,0.00}{##1}}}
\@namedef{PYG@tok@ni}{\let\PYG@bf=\textbf\def\PYG@tc##1{\textcolor[rgb]{0.44,0.44,0.44}{##1}}}
\@namedef{PYG@tok@na}{\def\PYG@tc##1{\textcolor[rgb]{0.41,0.47,0.13}{##1}}}
\@namedef{PYG@tok@nt}{\let\PYG@bf=\textbf\def\PYG@tc##1{\textcolor[rgb]{0.00,0.50,0.00}{##1}}}
\@namedef{PYG@tok@nd}{\def\PYG@tc##1{\textcolor[rgb]{0.67,0.13,1.00}{##1}}}
\@namedef{PYG@tok@s}{\def\PYG@tc##1{\textcolor[rgb]{0.73,0.13,0.13}{##1}}}
\@namedef{PYG@tok@sd}{\let\PYG@it=\textit\def\PYG@tc##1{\textcolor[rgb]{0.73,0.13,0.13}{##1}}}
\@namedef{PYG@tok@si}{\let\PYG@bf=\textbf\def\PYG@tc##1{\textcolor[rgb]{0.64,0.35,0.47}{##1}}}
\@namedef{PYG@tok@se}{\let\PYG@bf=\textbf\def\PYG@tc##1{\textcolor[rgb]{0.67,0.36,0.12}{##1}}}
\@namedef{PYG@tok@sr}{\def\PYG@tc##1{\textcolor[rgb]{0.64,0.35,0.47}{##1}}}
\@namedef{PYG@tok@ss}{\def\PYG@tc##1{\textcolor[rgb]{0.10,0.09,0.49}{##1}}}
\@namedef{PYG@tok@sx}{\def\PYG@tc##1{\textcolor[rgb]{0.00,0.50,0.00}{##1}}}
\@namedef{PYG@tok@m}{\def\PYG@tc##1{\textcolor[rgb]{0.40,0.40,0.40}{##1}}}
\@namedef{PYG@tok@gh}{\let\PYG@bf=\textbf\def\PYG@tc##1{\textcolor[rgb]{0.00,0.00,0.50}{##1}}}
\@namedef{PYG@tok@gu}{\let\PYG@bf=\textbf\def\PYG@tc##1{\textcolor[rgb]{0.50,0.00,0.50}{##1}}}
\@namedef{PYG@tok@gd}{\def\PYG@tc##1{\textcolor[rgb]{0.63,0.00,0.00}{##1}}}
\@namedef{PYG@tok@gi}{\def\PYG@tc##1{\textcolor[rgb]{0.00,0.52,0.00}{##1}}}
\@namedef{PYG@tok@gr}{\def\PYG@tc##1{\textcolor[rgb]{0.89,0.00,0.00}{##1}}}
\@namedef{PYG@tok@ge}{\let\PYG@it=\textit}
\@namedef{PYG@tok@gs}{\let\PYG@bf=\textbf}
\@namedef{PYG@tok@ges}{\let\PYG@bf=\textbf\let\PYG@it=\textit}
\@namedef{PYG@tok@gp}{\let\PYG@bf=\textbf\def\PYG@tc##1{\textcolor[rgb]{0.00,0.00,0.50}{##1}}}
\@namedef{PYG@tok@go}{\def\PYG@tc##1{\textcolor[rgb]{0.44,0.44,0.44}{##1}}}
\@namedef{PYG@tok@gt}{\def\PYG@tc##1{\textcolor[rgb]{0.00,0.27,0.87}{##1}}}
\@namedef{PYG@tok@err}{\def\PYG@bc##1{{\setlength{\fboxsep}{\string -\fboxrule}\fcolorbox[rgb]{1.00,0.00,0.00}{1,1,1}{\strut ##1}}}}
\@namedef{PYG@tok@kc}{\let\PYG@bf=\textbf\def\PYG@tc##1{\textcolor[rgb]{0.00,0.50,0.00}{##1}}}
\@namedef{PYG@tok@kd}{\let\PYG@bf=\textbf\def\PYG@tc##1{\textcolor[rgb]{0.00,0.50,0.00}{##1}}}
\@namedef{PYG@tok@kn}{\let\PYG@bf=\textbf\def\PYG@tc##1{\textcolor[rgb]{0.00,0.50,0.00}{##1}}}
\@namedef{PYG@tok@kr}{\let\PYG@bf=\textbf\def\PYG@tc##1{\textcolor[rgb]{0.00,0.50,0.00}{##1}}}
\@namedef{PYG@tok@bp}{\def\PYG@tc##1{\textcolor[rgb]{0.00,0.50,0.00}{##1}}}
\@namedef{PYG@tok@fm}{\def\PYG@tc##1{\textcolor[rgb]{0.00,0.00,1.00}{##1}}}
\@namedef{PYG@tok@vc}{\def\PYG@tc##1{\textcolor[rgb]{0.10,0.09,0.49}{##1}}}
\@namedef{PYG@tok@vg}{\def\PYG@tc##1{\textcolor[rgb]{0.10,0.09,0.49}{##1}}}
\@namedef{PYG@tok@vi}{\def\PYG@tc##1{\textcolor[rgb]{0.10,0.09,0.49}{##1}}}
\@namedef{PYG@tok@vm}{\def\PYG@tc##1{\textcolor[rgb]{0.10,0.09,0.49}{##1}}}
\@namedef{PYG@tok@sa}{\def\PYG@tc##1{\textcolor[rgb]{0.73,0.13,0.13}{##1}}}
\@namedef{PYG@tok@sb}{\def\PYG@tc##1{\textcolor[rgb]{0.73,0.13,0.13}{##1}}}
\@namedef{PYG@tok@sc}{\def\PYG@tc##1{\textcolor[rgb]{0.73,0.13,0.13}{##1}}}
\@namedef{PYG@tok@dl}{\def\PYG@tc##1{\textcolor[rgb]{0.73,0.13,0.13}{##1}}}
\@namedef{PYG@tok@s2}{\def\PYG@tc##1{\textcolor[rgb]{0.73,0.13,0.13}{##1}}}
\@namedef{PYG@tok@sh}{\def\PYG@tc##1{\textcolor[rgb]{0.73,0.13,0.13}{##1}}}
\@namedef{PYG@tok@s1}{\def\PYG@tc##1{\textcolor[rgb]{0.73,0.13,0.13}{##1}}}
\@namedef{PYG@tok@mb}{\def\PYG@tc##1{\textcolor[rgb]{0.40,0.40,0.40}{##1}}}
\@namedef{PYG@tok@mf}{\def\PYG@tc##1{\textcolor[rgb]{0.40,0.40,0.40}{##1}}}
\@namedef{PYG@tok@mh}{\def\PYG@tc##1{\textcolor[rgb]{0.40,0.40,0.40}{##1}}}
\@namedef{PYG@tok@mi}{\def\PYG@tc##1{\textcolor[rgb]{0.40,0.40,0.40}{##1}}}
\@namedef{PYG@tok@il}{\def\PYG@tc##1{\textcolor[rgb]{0.40,0.40,0.40}{##1}}}
\@namedef{PYG@tok@mo}{\def\PYG@tc##1{\textcolor[rgb]{0.40,0.40,0.40}{##1}}}
\@namedef{PYG@tok@ch}{\let\PYG@it=\textit\def\PYG@tc##1{\textcolor[rgb]{0.24,0.48,0.48}{##1}}}
\@namedef{PYG@tok@cm}{\let\PYG@it=\textit\def\PYG@tc##1{\textcolor[rgb]{0.24,0.48,0.48}{##1}}}
\@namedef{PYG@tok@cpf}{\let\PYG@it=\textit\def\PYG@tc##1{\textcolor[rgb]{0.24,0.48,0.48}{##1}}}
\@namedef{PYG@tok@c1}{\let\PYG@it=\textit\def\PYG@tc##1{\textcolor[rgb]{0.24,0.48,0.48}{##1}}}
\@namedef{PYG@tok@cs}{\let\PYG@it=\textit\def\PYG@tc##1{\textcolor[rgb]{0.24,0.48,0.48}{##1}}}

\def\PYGZbs{\char`\\}
\def\PYGZus{\char`\_}
\def\PYGZob{\char`\{}
\def\PYGZcb{\char`\}}

\def\PYGZam{\char`\&}
\def\PYGZlt{\char`\<}
\def\PYGZgt{\char`\>}
\def\PYGZsh{\char`\#}
\def\PYGZpc{\char`\%}
\def\PYGZdl{\char`\$}
\def\PYGZhy{\mbox{-}}
\def\PYGZsq{\textquotesingle}
\def\PYGZdq{\char`\"}
\def\PYGZti{\char`\~}

\makeatother
\VerbatimPygments{\PYG}{\PYG}
\fvset{commandchars=\\\{\},breaklines,fontsize=\footnotesize,
  xleftmargin=8pt,numbers=left,numbersep=5pt}

\newcommand{\ourtool}{\mbox{\textsc{SysAudit}}\xspace}

\title{From LLM Reasoning to Verified Behavior: Execution-Grounded Specification Induction for Compatibility Auditing}
\author{
    Yuchen Zhang\textsuperscript{\rm 1}\textsuperscript{\rm 2}\equalcontrib,
    Yuwei Liu\textsuperscript{\rm 2}\equalcontrib\corresponding,
    Yanhao Wang\textsuperscript{\rm 3},
    Minghua Wang\textsuperscript{\rm 2},
    Lin Huang\textsuperscript{\rm 2}
}
\affiliations{
    \textsuperscript{\rm 1}Guangzhou Institute of Technology, Xidian University, Guangzhou, China\\
    \textsuperscript{\rm 2}Ant Group, Hangzhou, China\\
    \textsuperscript{\rm 3}Shanghai Jiao Tong University, Shanghai, China\\

    26181214257@stu.xidian.edu.cn,
    \{lyw458372, minghua.wmh, linyu.hl\}@antgroup.com,
    wangyanhao136@gmail.com
}

\begin{document}
\maketitle
\begin{abstract}
Large language models (LLMs) can reason about software behavior from documentation and source code, but their conclusions are difficult to check when requirements are implicit. In compatibility auditing, test suites encode behavioral expectations in individual tests, while direct LLM auditing can report differences that the systems do not exhibit.

We present \ourtool{}, an LLM-agent framework for execution-grounded specification induction and compatibility auditing. \ourtool{} independently infers a specification for each implementation, expressing each claim as a condition and an expected observable outcome. It generates probes to test and refine claims on the corresponding system, then aligns the supported claims under a shared schema to identify candidate differences. For each candidate, \ourtool{} checks that the preconditions hold on both systems and reports a divergence only if the probes reproduce the predicted difference.

We evaluated \ourtool{} on all 239 system calls implemented by Asterinas, a memory-safe, Linux-compatible operating system. Across three runs, \ourtool{} found 18 distinct compatibility bugs that Asterinas developers confirmed. Direct LLM auditing found 12, Syzkaller found 8, and each of the three syscall test suites found at most 4. These results demonstrate that execution-grounded, falsifiable reasoning can make LLM agents more reliable for semantic analysis under implicit behavioral requirements.
\end{abstract}

\begin{links}
    \link{Code}{https://github.com/Marsman1996/SysAudit}
    \link{Extended version}{https://arxiv.org/abs/2612.12648}
\end{links}

\section{Introduction}
\label{sec:intro}

\begin{figure}[t]
    \centering
    \includegraphics[width=\columnwidth]{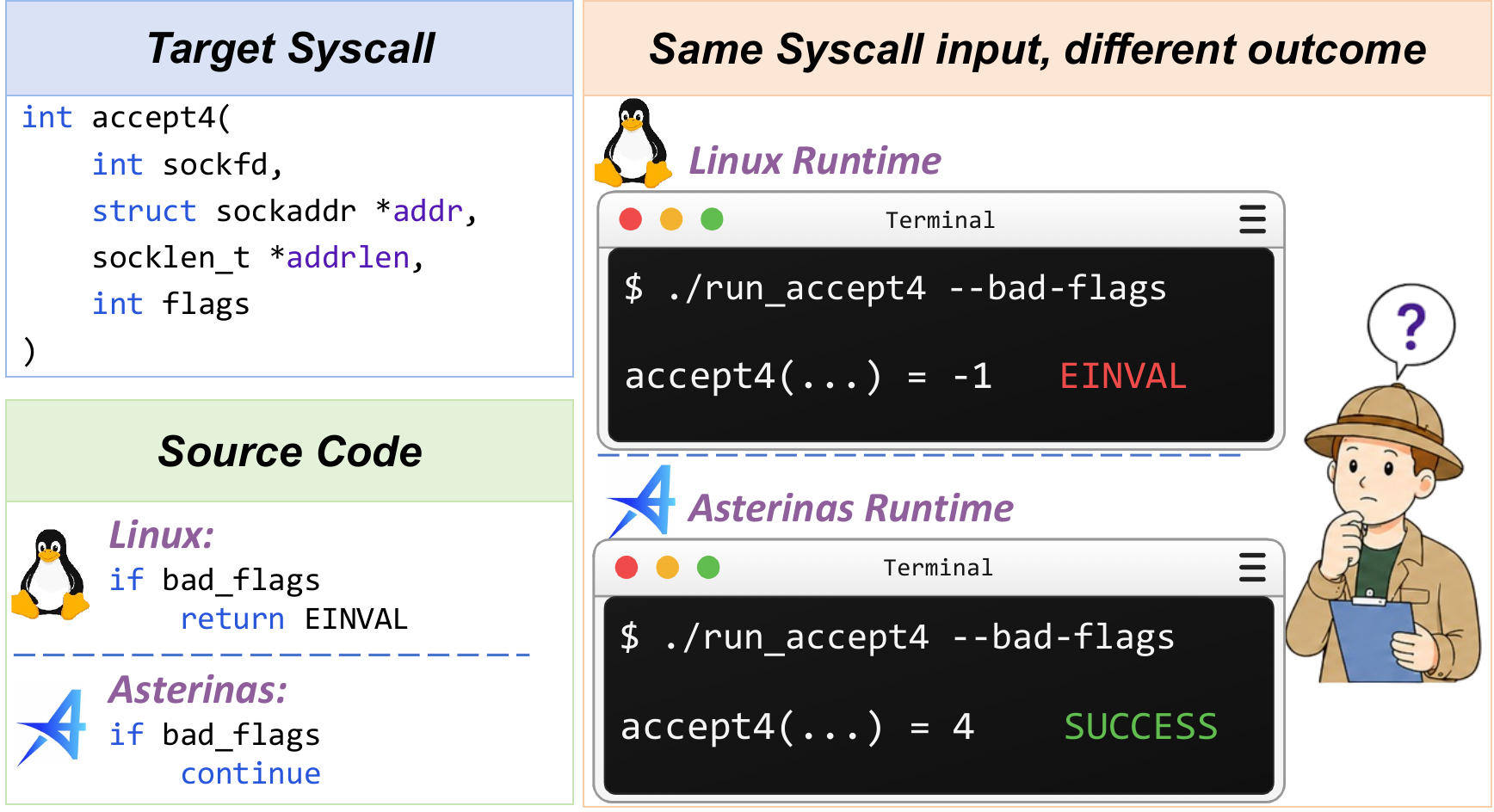}
    \caption{Motivating example of a behavioral divergence in
    \texttt{accept4}. Given the same invocation with unsupported flag
    bits, Linux rejects the call with \texttt{EINVAL}, whereas
    Asterinas silently discards the unsupported bits and succeeds.}
    \label{fig:moti}
\end{figure}

Large language models (LLMs) are increasingly used as semantic reasoners over large software repositories, yet their conclusions are least reliable when the relevant requirements are implicit, scattered across heterogeneous evidence, and observable only through execution. Compatibility auditing between independently developed systems is a representative instance of this challenge. Memory-safe operating-system reimplementations such as Asterinas~\cite{peng2025asterinas} aim to support the Linux ecosystem, but matching syscall signatures and ABI-visible data structures is insufficient. Practical compatibility also depends on validation order, error precedence, partial updates, blocking behavior, state changes, and flag interactions. These semantics are not captured by a single authoritative specification; they are distributed across man pages, kernel code, tests, and implementation conventions. As a result, an implementation may appear interface-compatible while diverging only under uncommon states or argument combinations. Figure~\ref{fig:moti} shows such a case: Linux and Asterinas expose the same \texttt{accept4} interface, but they handle unsupported flag bits differently.

Existing approaches execute real workloads, but they do not expose the semantic space they cover. Conformance suites such as LTP~\cite{larson2002testing}, kselftest~\cite{kselftest}, and gVisor's syscall tests~\cite{gvisor}, as well as differential testing and fuzzing~\cite{petsios2017nezha}, ground findings in executions. However, their semantic knowledge remains implicit in individual test cases, assertions, and generators, making it difficult to identify which behavioral dimensions have not been checked. Syscall specification-recovery systems~\cite{corina2017difuze,sun2022ksg, chen2021syzgen,hao2023syzdescribe,hao2025syzspec,yang2025kernelgpt} recover argument formats, value constraints, resources, and dependencies for fuzzing, but they do not produce outcome-oriented contracts that can be aligned across independent implementations. Formal executable specifications~\cite{ridge2015sibylfs} provide precise oracles, but their manual construction is expensive and has limited coverage for evolving OS interfaces.

LLMs can integrate dispersed evidence from documentation, source code, and tests, but directly asking an LLM to judge compatibility is not a sound oracle. The model may hallucinate undocumented requirements, miss control-flow-dependent behavior, misread helper functions, or produce plausible reports unsupported by executions. A second LLM checker does not eliminate the problem because it may share the same incorrect assumptions. The central question is therefore how to turn LLM reasoning into a reliable semantic artifact without trusting the model's final conclusion.

Our key insight is to make LLM reasoning \emph{hypothesis-driven and execution-grounded}. The key representation for reliable LLM-based auditing is not a natural-language report, but a set of machine-checkable behavioral hypotheses that can be independently grounded and aligned. Each hypothesis states a triggering condition and an observable outcome, such as an error code, output update, state change, or blocking result.

We present \ourtool{}, an execution-grounded LLM-agent framework for compatibility auditing under implicit behavioral requirements. \ourtool{} first induces independent behavioral specifications for the reference and target systems under a shared claim schema. It then refines compatibility-relevant claims using system-specific probes, aligns only validated claims to generate candidate semantic differences, and confirms only those candidates that lead to observable cross-system divergences.

We instantiate \ourtool{} for Linux syscall compatibility and evaluate it on all 239 syscalls implemented by Asterinas. \ourtool{} finds 18 developer-confirmed compatibility bugs. LTP, kselftest, and gVisor's syscall suite find 3, 0, and 4 confirmed bugs, respectively. Syzkaller finds 8 and direct LLM auditing finds 12. \ourtool{} constrains model reasoning by requiring explicit behavioral claims and checking them against observed behavior. Across three runs, the full workflow finds 18 distinct bugs, compared with 13 without execution-guided refinement and 16 with prose specifications.

This paper makes the following contributions:

\begin{itemize}
\item We formulate compatibility auditing under implicit behavioral
requirements as execution-grounded specification induction, where LLM-generated semantic claims are machine-checkable hypotheses rather than trusted conclusions.

\item We design \ourtool{}, a four-stage LLM-agent framework combining
a shared behavioral-claim schema, bounded execution-guided refinement, rule-checked semantic alignment, and difference-guided validation.

\item We evaluate \ourtool{} on Linux syscall compatibility for
Asterinas, discovering 18 developer-acknowledged incompatibility bugs and outperforming established syscall test suites and a direct LLM-based auditing baseline.
\end{itemize}
\section{Related Work}
\label{sec:related}

\noindent\textbf{Syscall testing and differential analysis.} LTP~\cite{larson2002testing}, kselftest~\cite{kselftest}, and gVisor's syscall suite~\cite{gvisor} encode large collections of syscall invocations with expected outcomes. Differential testing and fuzzing execute generated inputs on multiple implementations to expose crashes or behavioral differences~\cite{petsios2017nezha}, and kernel fuzzers such as Syzkaller~\cite{syzkaller} scale input exploration through coverage feedback. Fuzzing work has targeted panic-prone paths in Rust kernels~\cite{liu2026rusyfuzz} and used LLMs to generate fuzzing harnesses for library APIs~\cite{liu2025promefuzz}. DrWASI~\cite{zhang2026drwasi} uses an LLM to generate test seeds, mutates inputs and execution environments, and compares outcomes across WASI runtimes. \ourtool{} uses differences between behavioral claims to select the conditions and outcomes to test across implementations. For these test suites and fuzzers, execution makes findings concrete, but behavioral knowledge remains implicit in tests, assertions, and generators.

\noindent\textbf{Automatic syscall specification generation.} Prior systems recover syscall or driver-interface specifications for kernel fuzzing. DIFUZE~\cite{corina2017difuze}, KSG~\cite{sun2022ksg}, SyzGen~\cite{chen2021syzgen}, SyzDescribe~\cite{hao2023syzdescribe}, SyzGen++~\cite{chen2024syzgen++}, SyzSpec~\cite{hao2025syzspec}, and KernelGPT~\cite{yang2025kernelgpt} infer argument layouts, value constraints, resource types, dependencies, or fuzzing templates from source code, binaries, traces, symbolic execution, and LLM-assisted repair. These specifications primarily support input generation. \ourtool{} instead induces outcome-oriented claims under a schema shared by a reference system and an independent implementation. The claims describe observable semantics such as validation rules, error precedence, blocking behavior, output updates, and state transitions, which can be execution-refined and aligned for compatibility auditing.

\begin{figure*}[t]
    \centering
    \includegraphics[width=\textwidth]{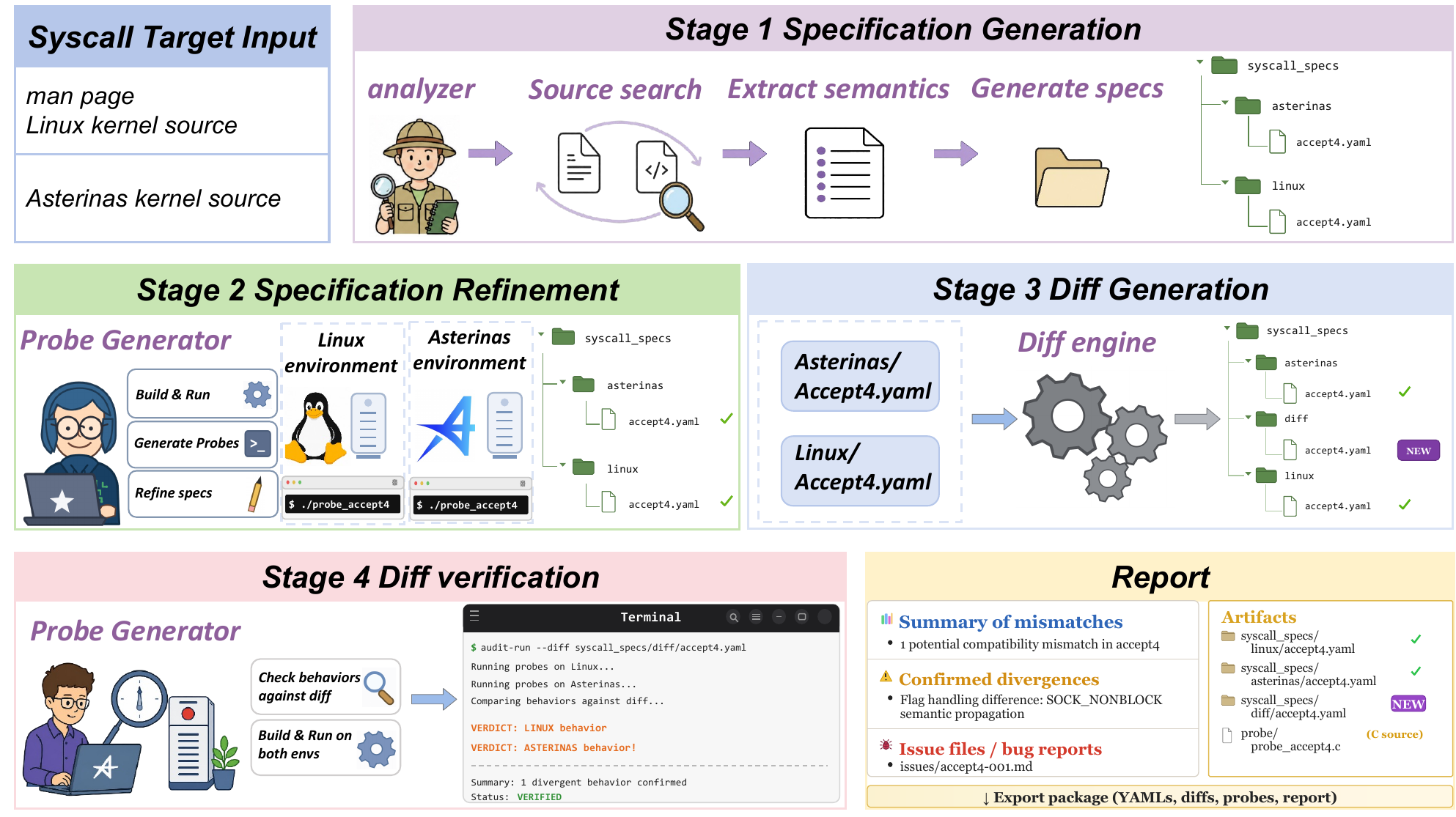}
    \caption{
    Workflow of \ourtool{}.
    For each syscall, Stage~1 independently generates initial specifications for Linux and Asterinas. Stage~2 produces execution-supported claims on each system. Stage~3 aligns those claims to identify candidate differences. Stage~4 collects paired observations. For \#3367, Linux rejects unsupported flags and Asterinas accepts them. The audit report records the refined claims, their diff, the validation probe, and the two observed outcomes.
}
    \label{fig:workflow}
\end{figure*}

\noindent\textbf{Executable specifications and formal models.} When behavioral contracts are available, executable and formal specifications can serve as precise testing oracles.
SibylFS~\cite{ridge2015sibylfs} uses an executable POSIX file-system specification as a testing oracle.
\citet{ntzik2018concurrent} use concurrent separation logic to specify how path lookups and directory updates can interleave in POSIX file systems.
Such models offer strong semantic guarantees but require substantial expert effort to build and maintain. AutoSpec+~\cite{wen2026autospec} uses an LLM to synthesize formal program annotations and a symbolic verifier to guide refinement. LLMs can accelerate formal verification of Rust programs by generating verification harnesses, specifications, and proofs~\cite{wang2026harnessllm,wang2026kapilot,yang2025autoverus,liu2026kverus,jiang2026starverus,zhang2026semanticchunking}. The resulting guarantees depend on the properties expressed in the specifications. For syscall compatibility, \ourtool{} infers behavioral claims from documentation and source code and uses execution to check which claims hold under the tested conditions.

\noindent\textbf{LLM agents with execution feedback.} RepoAudit~\cite{guo2025repoaudit} explores repository code and validates candidate findings to reduce false reports. RFCAudit~\cite{zheng2025rfcaudit} checks protocol implementations against requirements drawn from RFCs. Syscall documentation can leave behavior unspecified or disagree with the implementation. \ourtool{} uses execution results from each system to refine its inferred behavioral claims. It aligns the supported claims across systems and tests candidate differences by comparing the outcomes of paired executions.
\section{\ourtool}
\label{sec:design}

\subsection{Workflow Overview}
\label{sec:workflow-overview}

\ourtool{} audits compatibility by converting LLM reasoning into explicit, execution-testable hypotheses. Given a target syscall, a reference implementation, and a target implementation, it searches for inputs and system states under which the two implementations exhibit different externally observable behavior, including return values, \texttt{errno}, output arguments, blocking, resource state, and flag interactions. Figure~\ref{fig:workflow} summarizes the workflow: \ourtool{} independently induces behavioral specifications for Linux and Asterinas, refines their claims through system-specific execution, aligns the validated claims, and validates candidate differences using cross-system probes.

\begin{algorithm}[t]
\caption{Execution-grounded compatibility auditing}
\label{alg:sysaudit}
\begin{algorithmic}[1]
\REQUIRE syscall $s$, reference $R$, target $T$, evidence $E_R,E_T$, refinement budget $K$
\ENSURE confirmed incompatibilities $B$
\STATE $S_R \leftarrow \mathrm{GenerateSpec}(s,E_R)$
\STATE $S_T \leftarrow \mathrm{GenerateSpec}(s,E_T)$
\FORALL{$I \in \{R,T\}$}
  \STATE $Q_I \leftarrow \mathrm{Select}(S_I)$ \COMMENT{prioritize behavioral claims}
  \STATE $V_I \leftarrow \mathrm{RefineOrDrop}(Q_I,I,K)$
\ENDFOR
\STATE $\bar{S}_R \leftarrow \mathrm{Normalize}(V_R)$
\STATE $\bar{S}_T \leftarrow \mathrm{Normalize}(V_T)$
\STATE $D \leftarrow \mathrm{AlignAndDiff}(\bar{S}_R,\bar{S}_T)$
\STATE $B \leftarrow \emptyset$
\FORALL{candidate $d \in D$}
  \STATE $p_d \leftarrow \mathrm{SynthesizeDiffProbe}(d)$
  \STATE $o_R,o_T \leftarrow \mathrm{Execute}(p_d,R), \mathrm{Execute}(p_d,T)$
  \IF{$\mathrm{Valid}(o_R,o_T)$ and $\mathrm{Different}(o_R,o_T,d)$}
    \STATE $B \leftarrow B \cup \{(d,o_R,o_T,p_d)\}$
  \ENDIF
\ENDFOR
\RETURN $B$
\end{algorithmic}
\end{algorithm}

In Algorithm~\ref{alg:sysaudit}, $S_I$ retains the specification and its metadata. $Q_I$ orders behavioral claims for refinement on implementation $I$. $\mathrm{RefineOrDrop}$ returns the execution-supported claims in $V_I$. Normalization maps them to canonical forms $\bar S_R$ and $\bar S_T$, which $\mathrm{AlignAndDiff}$ compares to produce the set of candidate differences. For each candidate difference $d$, \textsc{Valid} checks that the setup succeeded on both systems, and \textsc{Different} compares the observations relevant to $d$, ignoring incidental values such as file descriptors and addresses.

\subsection{Behavioral Specification}
\label{sec:behavioral-specification}

Behavioral semantics refers to the observable behavior of a syscall for given inputs and system state. A behavioral specification describes one implementation as a set of independently testable claims. We represent each claim as
\[
c = \langle id, category, condition, outcome, status \rangle,
\]
where a behavioral claim states an input or state condition and the expected observable outcome. Its status changes from \textit{unvalidated} to \textit{validated} when execution on that implementation supports the outcome in the tested state. Categories cover argument validation, error conditions and precedence, return values, output updates, blocking, resource-state changes, and flag interactions.

The schema focuses on outcomes rather than interface shape. It does not merely record that an argument is an integer or pointer; it records what observable behavior should occur when a condition holds. Conditions are stored in normalized textual forms over syscall arguments, resources, and state predicates, while outcomes use a controlled vocabulary whenever possible. This makes each claim a falsifiable hypothesis and gives the diff stage a semantic unit finer than a whole syscall but more stable than raw source-code text. Claim identifiers are generated by the LLM and used only as hints, because independent specifications may name equivalent behavior differently. Claim alignment matches corresponding claims across implementations using their categories, normalized conditions, and outcomes.

All LLM outputs are parsed against this schema before execution. Malformed claims, unsupported categories, missing fields, and non-canonical outcomes trigger bounded regeneration up to the retry budget of the corresponding agent stage; outputs that remain invalid are discarded. This validation keeps free-form model text from entering later stages as if it were a behavioral specification.

Listing~\ref{code:spec-accept4} shows refined specification fragments for \texttt{accept4}. The negative-length entries assume a non-null \texttt{addr}. They align across systems. The unsupported-flags entry appears only on Linux. The enclosing \texttt{EINVAL} key supplies the outcome, \texttt{when} gives the condition, and \texttt{verified} records execution support. The diff places the same identifier under \texttt{only\_left}. The flag condition remains a candidate difference until a probe exercises it on both systems. The full claim, normalized diff, and validation probe can be found in the Appendix (Section~\ref{app:accept4-example}).

\begin{listing}[tb]
\caption{
    Refined specification fragments for \texttt{accept4}.
    Both systems return \texttt{EINVAL} for a negative length
    provided through \texttt{addrlen}, while only Linux rejects
    unsupported flag bits. \texttt{\$i} denotes the $i$-th
    syscall argument, and \texttt{*\$i} denotes the value
    referenced by a pointer argument.
}
\label{code:spec-accept4}
\begin{Verbatim}
\PYG{n+nt}{syscall}\PYG{p}{:}\PYG{+w}{ }\PYG{l+lScalar+lScalarPlain}{accept4}
\PYG{n+nt}{synopsis}\PYG{p}{:}\PYG{+w}{ }\PYG{l+s}{\PYGZdq{}int}\PYG{n+nv}{ }\PYG{l+s}{accept4(int}\PYG{n+nv}{ }\PYG{l+s}{sockfd,}\PYG{n+nv}{ }\PYG{l+s}{struct}\PYG{n+nv}{ }\PYG{l+s}{sockaddr}\PYG{n+nv}{ }\PYG{l+s}{*addr,}\PYG{n+nv}{ }\PYG{l+s}{socklen\PYGZus{}t}\PYG{n+nv}{ }\PYG{l+s}{*addrlen,}\PYG{n+nv}{ }\PYG{l+s}{int}\PYG{n+nv}{ }\PYG{l+s}{flags)\PYGZdq{}}
\PYG{c+c1}{\PYGZsh{} Specifications of Linux}
\PYG{n+nt}{EINVAL}\PYG{p}{:}
\PYG{+w}{ }\PYG{n+nt}{conditions}\PYG{p}{:}
\PYG{+w}{  }\PYG{p+pIndicator}{\PYGZhy{}}\PYG{+w}{ }\PYG{n+nt}{when}\PYG{p}{:}\PYG{+w}{ }\PYG{l+s}{\PYGZdq{}*\PYGZdl{}3}\PYG{n+nv}{ }\PYG{l+s}{\PYGZlt{}}\PYG{n+nv}{ }\PYG{l+s}{0\PYGZdq{}}
\PYG{+w}{  }\PYG{p+pIndicator}{\PYGZhy{}}\PYG{+w}{ }\PYG{n+nt}{when}\PYG{p}{:}\PYG{+w}{ }\PYG{l+s}{\PYGZdq{}(\PYGZdl{}4}\PYG{n+nv}{ }\PYG{l+s}{\PYGZam{}}\PYG{n+nv}{ }\PYG{l+s}{\PYGZti{}(SOCK\PYGZus{}CLOEXEC}\PYG{n+nv}{ }\PYG{l+s}{|}\PYG{n+nv}{ }\PYG{l+s}{SOCK\PYGZus{}NONBLOCK))}\PYG{n+nv}{ }\PYG{l+s}{!=}\PYG{n+nv}{ }\PYG{l+s}{0\PYGZdq{}}
\PYG{c+c1}{\PYGZsh{} Specifications of Asterinas}
\PYG{n+nt}{EINVAL}\PYG{p}{:}
\PYG{+w}{ }\PYG{n+nt}{conditions}\PYG{p}{:}
\PYG{+w}{  }\PYG{p+pIndicator}{\PYGZhy{}}\PYG{+w}{ }\PYG{n+nt}{when}\PYG{p}{:}\PYG{+w}{ }\PYG{l+s}{\PYGZdq{}*\PYGZdl{}3}\PYG{n+nv}{ }\PYG{l+s}{\PYGZlt{}}\PYG{n+nv}{ }\PYG{l+s}{0\PYGZdq{}}
\end{Verbatim}
\end{listing}

\subsection{Specification Generation}
\label{sec:spec-generation}

Specification generation induces claims independently for the reference and target systems. For Linux, \ourtool{} combines the syscall manual page with kernel source code: documentation provides interface-level semantics, while source code exposes validation order, error propagation, partial updates, and undocumented corner cases. If documentation and code disagree, the Linux implementation is treated as the reference behavior to audit against rather than as a normative standard, and the inferred behavior is resolved through execution. For Asterinas, \ourtool{} explores the syscall entry point and transitive helpers involved in validation, flag conversion, resource lookup, user-memory access, blocking, error translation, and state changes.

The LLM converts collected evidence into claims under the shared schema. Each initial claim contains a condition, outcome, category, and identifier, and starts as \textit{unvalidated}. The Linux and Asterinas specifications are generated separately rather than by asking whether Asterinas satisfies a Linux specification. This prevents behavior inferred from one implementation from being copied into the other and preserves asymmetric evidence, which is important for finding missing checks or extra target behavior.

\subsection{Execution-Guided Refinement}
\label{sec:spec-refinement}

\paragraph{Claim selection.}
\ourtool{} refines claims whose truth affects observable compatibility: boundary checks, error conditions and precedence, flag combinations, blocking behavior, output updates, and persistent state changes. Claims involving conflicting evidence, deep helper calls, or complex control flow are also selected. Pure metadata such as syscall numbers and unambiguous signatures is normally left unexecuted.

\paragraph{Probe synthesis and validity.}
The LLM synthesizes system-specific probes with the setup and cleanup needed for each test. A probe can test several related claims. The framework compiles and runs each probe and records its results by claim. For each claim, the probe checks that the required conditions hold before comparing the observed and expected outcomes. For example, the \texttt{accept4} probe establishes a listening socket and a pending connection before testing how the kernel handles unsupported flags. A build or setup failure leaves the claim untested.

\paragraph{Claim state transition.}
When execution on the corresponding implementation produces the expected outcome under the stated conditions, \ourtool{} marks the claim as \textit{validated}. If the observed outcome contradicts the claim, the LLM uses that observation to revise it. A revision prompt can be found in the Appendix (Section~\ref{app:prompts}, Listing~\ref{code:prompt-fix-spec}). If the revision introduces a condition or outcome that the observation did not establish, \ourtool{} tests it with a further probe if a refinement attempt remains. Only claims supported by execution in their current form proceed to alignment.

\subsection{Claim Alignment and Diff Generation}
\label{sec:diff-generation}

Before comparison, \ourtool{} normalizes each validated claim. Implementation-specific argument names are replaced with positional symbols such as \texttt{\$i}, pointer dereferences with \texttt{*\$i}, and outcomes with canonical forms such as symbolic error codes, successful returns, output updates, state changes, and blocking results. Normalization removes superficial naming differences without erasing observable semantics.

The diff engine combines rules with LLM-based semantic alignment. Rules group claims by syscall and category and check structural well-formedness. Within each group, the LLM aligns semantically corresponding claims using normalized conditions, outcomes, and identifier hints. Rule-based checks then classify each alignment as a \textit{match}, \textit{mismatch}, \textit{Linux-only}, or \textit{Asterinas-only}. A match contains equivalent behavior; a mismatch contains corresponding behavior with different conditions or outcomes; one-sided claims have no semantic counterpart. These classifications are candidate differences rather than reports, because alignment errors or unreachable conditions may still remain. The rule checks enforce one-to-one claim use within each group, category compatibility, canonical outcome compatibility, and valid references to source claims. For example, error-code claims may align only with error-code outcomes, blocking claims only with blocking-related outcomes, and each reported diff must point to at least one validated source claim. These checks prevent the LLM from creating free-floating diffs unsupported by either specification. Misalignments are tolerated as candidate-generation errors because no diff is reported without cross-system validation.

\subsection{Difference Validation}
\label{sec:diff-validation}

For each candidate difference, \ourtool{} synthesizes a difference-guided probe that establishes the common preconditions, exercises the disputed input or state, and records the candidate-relevant observations on both systems. Whenever possible, the same source code and observation logic are used for Linux and Asterinas. For the \texttt{accept4} example, the probe creates a listening socket and pending connection, invokes \texttt{accept4} with an unsupported flag bit, and records the return value and \texttt{errno}.

A candidate is confirmed only if the preconditions are established on both systems and the observations differ on the behavior described by the candidate. Incidental differences such as concrete file-descriptor numbers, process identifiers, and memory addresses are ignored unless they are themselves the disputed outcome. Candidates with equivalent outcomes, invalid executions, or differences outside the candidate scope are discarded. Thus, validation denotes empirical evidence from real executions, not formal proof of specification completeness.

For each confirmed incompatibility, \ourtool{} exports the aligned claims, normalized diff, difference-guided probe, build and execution commands, observations, logs, and an issue-ready explanation.

\subsection{Implementation}
\label{sec:implementation}

\ourtool{} is implemented as a multi-stage LLM-agent workflow orchestrated with the Claude Agent SDK~\cite{anthropic2025buildingagents}. Each stage uses a fixed prompt template and a schema-specific output contract. The context supplied to the agent consists of the target syscall, retrieved documentation and code snippets, relevant artifacts from earlier stages, and the structured schema expected at that stage. The framework parses generated YAML files and probes before use. Each claim has a budget of $K$ refinement attempts, including the initial attempt and all retries. Representative prompt templates can be found in the Appendix (Section~\ref{app:prompts}).

Each syscall is processed in an isolated workspace, and intermediate YAML specifications, normalized diffs, probes, logs, and execution results are persisted after every stage so that failed model calls, builds, or executions can be resumed without restarting the audit. The Linux and Asterinas backends expose a common build-and-run interface while retaining system-specific configurations for Docker and QEMU. For every probe, \ourtool{} records the build result, standard output and error, exit status, timeout state, and generated artifacts.
\begin{table}[t]
\centering
\setlength{\tabcolsep}{2pt}
\begin{tabular*}{\columnwidth}{@{\extracolsep{\fill}}lrrrrr@{}}
\toprule
\textbf{Method} & \textbf{Probes} & \textbf{Syscalls} &
\textbf{LoC} & \textbf{Tokens} & \textbf{Bugs} \\
\midrule
\ourtool  & 1,273 & \textbf{239} & 67,185 & 2,401.8M & \textbf{18} \\
LTP       &   484 & 137          & 57,482 & N/A      & 3 \\
kselftest &    27 & 79           & 50,729 & N/A      & 0 \\
gVisor    & 2,308 & 131          & 61,986 & N/A      & 4 \\
LLM Audit &   461 & 142          & 56,893 & 2,401.8M & 12 \\
Syzkaller & 2,300 & 185          & 50,903 & N/A      & 8 \\
\bottomrule
\end{tabular*}
\caption{Comparison of \ourtool{} with existing compatibility auditing approaches.}
\label{tab:results}
\end{table}

\section{Experiments}
\label{sec:eval}

\begin{itemize}
\item \textbf{RQ1:} How effective is \ourtool{} at discovering
syscall compatibility bugs compared with compatibility test suites, Syzkaller, and direct LLM auditing?
\item \textbf{RQ2:} How does the underlying language model affect
\ourtool{}?
\item \textbf{RQ3:} What is the contribution of each major
component in the \ourtool{} workflow?
\end{itemize}

\subsection{Experiment Setup}
\noindent\textbf{Target.} We evaluate \ourtool{} on all 239 system calls implemented by Asterinas v0.17.2, using Linux v7.0 as the reference implementation. Both systems are built from their official release versions and target the x86-64 architecture.

\noindent\textbf{Execution environment.} The host had 52 physical CPU cores (two Intel Xeon Gold 6230R processors) and 128\,GB of RAM. Linux probes ran in a Docker container. Asterinas ran as a QEMU guest in its official Docker environment. Each probe had a 300-second timeout.

\noindent\textbf{Metrics and counting protocol.} We count a bug only when a test establishes the required preconditions on both systems and observes a behavioral difference relevant to the reported incompatibility, and an Asterinas developer explicitly confirms the issue in a pull-request or issue comment. With LLM assistance, we grouped findings by root cause and submitted one report per root cause. Syscall coverage counts the implemented syscall entry points exercised at least once, while source coverage counts the distinct Asterinas lines executed under the same instrumentation. For LLM-based methods, token usage includes all model calls.

\noindent\textbf{LLM setup.} We used GLM-5.2~\cite{zeng2026glm} by default at temperature 1 for specification generation, refinement, difference generation, validation, and probe synthesis. We set the refinement budget to $K=3$. We repeated stochastic configurations with identical prompts, inputs, model settings, and execution environments.

\noindent\textbf{Baselines.} LLM Audit generated reports and probes directly from both implementations. We matched LLM Audit to \ourtool{} in model family, repository evidence, tools, syscall scope, and per-run token budget.
We also evaluated Syzkaller~\cite{syzkaller}, LTP 20250930, kselftest v6.18, and gVisor release-20251215.0. Across the three test suites, we excluded 2,393 tests that required features Asterinas developers confirmed were unavailable or only partially supported in v0.17.2.

\subsection{Comparison with Existing Approaches}

\begin{figure}[t]
    \centering
    \includegraphics[width=\columnwidth]{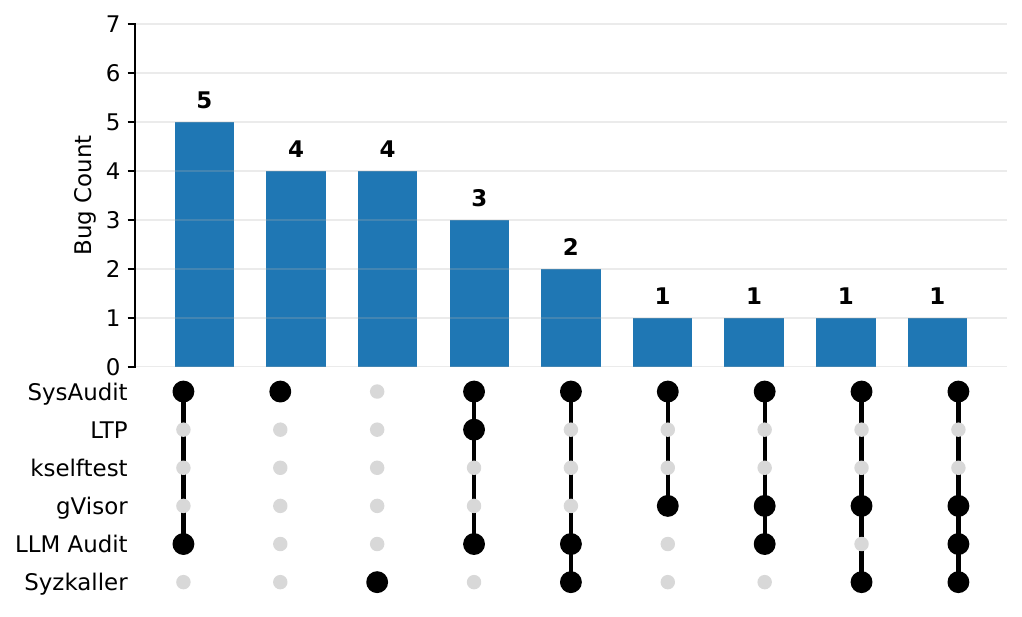}
    \caption{Overlap in bug discoveries across auditing methods. Black dots identify a combination of methods. The bar above them counts the developer-confirmed root causes found by that exact combination.}
    \label{fig:bug_upset}
\end{figure}

Table~\ref{tab:results} reports the testing scale, syscall coverage, Asterinas source coverage, token use, and confirmed compatibility bugs. Across three runs, \ourtool{} exercised all 239 entry points and found 18 distinct bugs. LLM Audit exercised 142 entry points, covered 56,893 Asterinas source lines, and found 12 of those 18 bugs. Syzkaller exercised 185 entry points and found eight distinct bugs across three runs. \ourtool{} also found four of these bugs and missed the other four. LTP, kselftest, and gVisor found three, zero, and four bugs, respectively. \ourtool{} covered 67,185 Asterinas source lines, compared with 50,729 to 61,986 for the three test suites. The three test suites collectively found seven distinct root causes, all among the 18 found by \ourtool{}. The per-bug discovery matrix can be found in the Appendix (Section~\ref{app:bugs}).
Figure~\ref{fig:bug_upset} shows 22 distinct root causes across the six methods. Four were found only by \ourtool{} and four only by Syzkaller.

Of the 10,346 behavioral claims generated for Linux and Asterinas, 1,121 (10.8\%) lacked sufficient execution evidence and were discarded. A behavior lost here can escape comparison. Stage~3 identified 56 candidate differences, of which 18 passed paired validation. Asterinas developers confirmed all 18 bugs and fixed 16 of them.

Specification generation, refinement, claim alignment and diff generation, and paired validation consumed approximately 376M, 655M, 15M, and 1,356M tokens, respectively. Paired validation accounted for about 56\% of token use.

These results support the design choice behind \ourtool{}: manually written suites provide execution evidence but leave behavioral coverage implicit, while direct LLM auditing can reason over repositories but lacks an explicit, grounded representation for comparing semantics. \ourtool{} combines the two by inducing structured claims, grounding them with execution, and validating only candidate differences that produce observable cross-system outcomes.

\subsection{Effect of the Underlying LLM}

\begin{table}[t]
\centering
\begin{tabular}{lrr}
\toprule
\textbf{LLM} & \textbf{Average Bugs} & \textbf{Union Bugs} \\
\midrule
GLM-5.2           & $\mathbf{17.3 \pm 0.6}$ & \textbf{18} \\
DeepSeek-V4-Pro   & $11.7 \pm 1.5$          & 13  \\
DeepSeek-V4-Flash & $11.0 \pm 1.0$          & 12  \\
MiniMax-M2.5      & $4.3 \pm 1.5$           & 6   \\
\bottomrule
\end{tabular}
\caption{Effect of the underlying LLM choice on bug discovery. Mean confirmed bugs per run ($\pm$ sample SD) and distinct bugs across three runs.}
\label{tab:llm}
\end{table}

To evaluate the impact of the underlying language model, we replace the default GLM-5.2 model with DeepSeek-V4-Pro, DeepSeek-V4-Flash~\cite{xu2026deepseek}, and MiniMax-M2.5~\cite{chen2026minimax} while keeping the agent workflow, prompts, temperature, and all other experimental settings unchanged. Table~\ref{tab:llm} summarizes the number of confirmed bugs discovered by \ourtool{} under different language models.

GLM-5.2 discovers an average of 17.3 bugs per run and 18 distinct bugs across the three runs. DeepSeek-V4-Pro, DeepSeek-V4-Flash, and MiniMax-M2.5 discover averages of 11.7, 11.0, and 4.3 bugs per run, respectively, with union counts of 13, 12, and 6. GLM-5.2 also found every bug discovered by the other models (see the discovery matrix in the Appendix, Section~\ref{app:bugs}). The drop is consistent with weaker models producing lower-quality behavioral claims or probes, but the same confirmation criterion is applied to every model.

Despite the performance differences, all evaluated models discover nontrivial confirmed bugs. Across the three-run unions, MiniMax-M2.5 identifies 33.3\% of the bugs found by GLM-5.2, while DeepSeek-V4-Flash and DeepSeek-V4-Pro recover 66.7\% and 72.2\%, respectively. This suggests that \ourtool{} benefits from stronger models but is not tied to a single model: execution-grounded refinement and difference-guided validation remain the common mechanism across all configurations.

Overall, advances in model reasoning are likely to improve \ourtool{}, while the framework provides a model-agnostic structure for turning LLM outputs into validated compatibility evidence.

\subsection{Ablation Study}
\label{sec:ablation}

\begin{table}[t]
    \centering
    \begin{tabular}{@{}lrr@{}}
        \toprule
        \textbf{Configuration} &
        \textbf{Average Bugs} &
        \textbf{Union Bugs} \\
        \midrule
        \ourtool{}
            & $\mathbf{17.3 \pm 0.6}$ & \textbf{18} \\
        w/o spec. refinement
            & $10.7 \pm 2.1$ & 13 \\
        w/o Linux source
            & $9.7 \pm 0.6$ & 10 \\
        w/o structured claims & $14.0 \pm 2.0$ & 16 \\
        w/o claim alignment & $16.3 \pm 0.6$ & 17 \\
        \bottomrule
    \end{tabular}
    \caption{Ablation study. Mean confirmed bugs per run (± sample SD) and distinct bugs across three runs.}
    \label{tab:ablation}
\end{table}

We evaluate four ablated variants of \ourtool{} while keeping the underlying language model and all other settings unchanged. \textit{w/o spec. refinement} removes Stage~2 and directly compares the initially generated specifications, whereas \textit{w/o Linux source} excludes the Linux kernel source from specification generation and relies only on the syscall manual page for reference-system semantics. As shown in Table~\ref{tab:ablation}, removing specification refinement reduces the average number of confirmed bugs from 17.3 to 10.7, with the three-run union decreasing from 18 to 13. Removing Linux source evidence reduces the average to 9.7 bugs and the union to 10.

The \textit{w/o structured claims} variant replaces structured claims with prose behavioral specifications and retains execution-guided refinement and paired validation. It found 16 bugs. In the \textit{w/o claim alignment} variant, the LLM receives the two refined structured specifications for the same syscall and proposes differences directly in Stage~3. This variant found 17 bugs. The full workflow found 18.

Across the three default-model runs, execution-guided refinement revised
an average of 524 out of 4,850 Asterinas claims (10.8\%) and 77 out of 5,496
Linux claims (1.4\%). Although only 5.8\% of all claims were revised,
removing refinement reduced the confirmed-bug union from 18 to 13,
showing that selective execution-driven corrections materially affect
compatibility reasoning.

Without specification refinement, \ourtool{} misses five bugs involving \texttt{mmap}, \texttt{getsockopt}, \texttt{memfd\_create}, and \texttt{pidfd\_send\_signal}. These misses arise when specifications inferred from static evidence contain incomplete conditions or inaccurate outcomes, preventing the diff engine from identifying the relevant semantic difference. Execution-guided refinement corrects inaccurate claims and filters unsupported ones before comparison.

Without Linux source evidence, \ourtool{} misses eight bugs. Manual pages provide useful interface-level semantics, but often omit implementation details such as validation order, boundary behavior, flag processing, partial updates, and internal error propagation.

Across three runs, the full workflow found 18 distinct bugs. Removing Linux source evidence had the largest effect on this count (8 fewer bugs), followed by removing specification refinement (5 fewer), structured claims (2 fewer), and claim alignment (1 fewer).
\section{Discussion and Future Work}
\label{sec:discussion}

\ourtool{} establishes compatibility evidence for the states its probes reach.
Asterinas explicitly targets Linux compatibility, and the comparison covers the syscall behavior of a single Asterinas release.
Using one target for the controlled comparisons limits their external validity, although the claim schema and workflow can also be applied to other implementations.
In a separate evaluation, \ourtool{} found six bugs that Redox OS maintainers fixed (Appendix~\ref{app:redox}).
Model choice affects discovery yield, while all findings follow the same cross-system validation standard.
Offline per-syscall analysis can run in parallel.
Persisted claims and probes could support incremental audits that regenerate and revalidate only claims affected by version changes, reducing repeated inference cost.
Future work could use formal specifications to express how a syscall's arguments and initial system state constrain its return value and the resulting system state.
\section{Conclusion}
We presented \ourtool{}, an execution-grounded LLM-agent framework for compatibility auditing under implicit and distributed behavioral requirements.
Rather than treating LLM-generated analyses as trusted conclusions, \ourtool{} represents inferred behaviors as structured, falsifiable specification claims, refines them using system-specific execution probes, and validates candidate differences through cross-system execution.
Applied to all 239 syscalls implemented by Asterinas, \ourtool{} discovered 18 developer-acknowledged compatibility bugs, substantially outperforming established syscall test suites and direct LLM-based auditing.
Our ablation results further show that both Linux source evidence and execution-guided specification refinement contribute substantially to bug discovery.
These findings demonstrate that organizing LLM reasoning around explicit behavioral claims and observable execution evidence provides a practical and reliable foundation for auditing semantic compatibility across independently developed software systems.
\section*{Acknowledgments}
We thank the anonymous reviewers for their constructive feedback.
We thank the Asterinas community for reviewing our bug reports and are especially grateful to Ruihan Li for the careful review of our findings.
This work was supported by Ant Group Research Intern Program.

\bibliography{aaai2027}

\clearpage
\appendix
\setcounter{secnumdepth}{2}
\newcommand{\GCheck}{\color{green}\Checkmark}
\newcommand{\RedCross}{\color{red}\XSolidBrush}

\section{Asterinas Bug Discovery Matrix}
\label{app:bugs}

Table~\ref{tab:bug-matrix} lists the 18 Asterinas bugs found by \ourtool{} and four additional bugs found only by Syzkaller. Each row represents one root cause.

\section{Bug Semantics and Root Causes}
\label{app:bug-semantics}

Table~\ref{tab:bug-semantics} summarizes the probe-observed behavior and
implementation root cause for the 18 bugs found by \ourtool{}. The Linux 7.0 reference kernel used the default configuration. For the 18 confirmed Asterinas bugs, the Linux probes produced the same outcomes on kernels 6.18 and 7.0.

\section{Per-Run Bug Counts}
\label{app:per-run}

Table~\ref{tab:per-run} gives the number of confirmed bugs in each run and the union across runs.

\section{End-to-End \texttt{accept4} Example}
\label{app:accept4-example}

Listings~\ref{code:accept4-linux-spec}--\ref{code:accept4-diff} present
the detailed records behind Listing~\ref{code:spec-accept4} in the main paper. They show excerpts of the refined Linux specification, refined
Asterinas specification, and normalized diff for \texttt{accept4}. They are
derived from the correspondingly named complete YAML artifacts in the
implementation repository. Unrelated \texttt{accept4} claims are omitted for
readability. Here, \texttt{\$i} denotes the $i$-th syscall argument and
\texttt{*\$i} denotes the value referenced by a pointer argument.

The refined specifications agree on seven validated claims spanning error
conditions, successful return behavior, and blocking behavior. Only the Linux
specification contains the validated claim that unsupported flag bits produce
\texttt{EINVAL}. The normalized diff therefore aligns the shared claims as
matches and retains the flag claim as a Linux-only candidate difference.

\subsection{Difference-Validation Probe}
\label{app:probe-example}

Listings~\ref{code:probe-accept4-setup} and
\ref{code:probe-accept4-verdict} illustrate how \ourtool{} validates the
\texttt{accept4} flag-handling difference. The probe establishes a listening
socket and a pending connection before invoking \texttt{accept4} with the
unsupported flag value \texttt{0x1}. It reports whether the call returns
\texttt{EINVAL}, succeeds, or produces an unexpected outcome.

\section{Selected Prompt Templates}
\label{app:prompts}

This section describes specification generation and presents three prompt templates for later stages. Braced tokens such as \texttt{\{syscall\}} denote runtime variables.

\subsection{Specification Generation}
\label{app:prompt-generation}

Listing~\ref{code:prompt-draft-specs} summarizes the inputs and output of specification generation. Each invocation receives evidence for one implementation and emits one behavioral specification under the shared schema. The two invocations run independently. On Linux, the manual page and the syscall implementation supply evidence for argument constraints, supported flags, error conditions, and side effects. On Asterinas, the syscall entry point and the helpers it calls supply the corresponding evidence. Each invocation writes its own YAML specification. The framework parses, normalizes, and checks the file against the shared schema before passing it to later stages. Within each category, the comparator uses normalized conditions and outcomes to align claims. An identifier provides a matching hint.

\subsection{Behavioral-Probe Synthesis}
\label{app:prompt-linux-poc}

The template in Listing~\ref{code:prompt-linux-poc} converts specification claims into bounded, self-contained
probes and requires compilation before execution in the isolated backend.

\subsection{Execution-Guided Specification Refinement}
\label{app:prompt-refinement}

The refinement template (Listing~\ref{code:prompt-fix-spec}) interprets probe observations,
marks supported claims as verified, and corrects claims contradicted by
execution. The log records what happened in the tested state. A revised claim requires a valid observation of its current condition and outcome. If the revision describes a condition or outcome the log did not establish, a further probe must supply that evidence.

\subsection{Difference-Validation Probe Synthesis}
\label{app:prompt-diff-poc}

The difference-validation template (Listing~\ref{code:prompt-diff-poc}) generates bounded probes for candidate
semantic differences and enforces explicit Linux/Asterinas verdicts.

\section{Application to Redox OS}
\label{app:redox}

We applied \ourtool{} to relibc, the C standard library developed by the Redox OS project.
Asterinas explicitly targets Linux compatibility, whereas Redox OS makes no such commitment.
We therefore report these findings as library bugs and count them separately from the Asterinas syscall compatibility results.
Table~\ref{tab:relibc-root-causes} lists the root causes of the six previously unreported bugs we found. The relibc maintainers merged fixes for all six.

\clearpage

\begin{table*}[t]
\centering
\small
\renewcommand{\arraystretch}{0.88}
\begin{tabular}{@{}llccccccccccc@{}}
\toprule
\textbf{ID} & \textbf{Syscall} & \textbf{SysA.} & \textbf{LTP} &
\textbf{KS} & \textbf{gV} & \textbf{Audit} & \textbf{Syz} & \textbf{Pro} &
\textbf{Flash} & \textbf{M2.5} & \textbf{-Ref.} & \textbf{-Src.} \\
\midrule
\#3353 & \texttt{mmap}               & \GCheck & \RedCross & \RedCross & \GCheck & \RedCross & \RedCross & \GCheck & \RedCross & \RedCross & \RedCross & \RedCross \\
\#3355 & \texttt{chown}              & \GCheck & \RedCross & \RedCross & \RedCross & \GCheck & \RedCross & \GCheck & \RedCross & \RedCross & \GCheck & \GCheck \\
\#3356 & \texttt{getcwd}             & \GCheck & \GCheck & \RedCross & \RedCross & \GCheck & \RedCross & \RedCross & \GCheck & \RedCross & \GCheck & \GCheck \\
\#3357 & \texttt{mknod}              & \GCheck & \RedCross & \RedCross & \GCheck & \GCheck & \RedCross & \GCheck & \GCheck & \GCheck & \GCheck & \GCheck \\
\#3358 & \texttt{arch\_prctl}        & \GCheck & \RedCross & \RedCross & \GCheck & \GCheck & \GCheck & \GCheck & \GCheck & \RedCross & \GCheck & \GCheck \\
\#3360 & \texttt{pidfd\_send\_signal}& \GCheck & \RedCross & \RedCross & \RedCross & \GCheck & \RedCross & \GCheck & \RedCross & \GCheck & \RedCross & \RedCross \\
\#3362 & \texttt{alarm}              & \GCheck & \RedCross & \RedCross & \RedCross & \RedCross & \RedCross & \RedCross & \GCheck & \RedCross & \GCheck & \GCheck \\
\#3367 & \texttt{accept4}            & \GCheck & \RedCross & \RedCross & \RedCross & \GCheck & \GCheck & \GCheck & \GCheck & \RedCross & \GCheck & \GCheck \\
\#3368 & \texttt{eventfd2}           & \GCheck & \RedCross & \RedCross & \RedCross & \GCheck & \RedCross & \GCheck & \GCheck & \RedCross & \GCheck & \GCheck \\
\#3370 & \texttt{getsockopt}         & \GCheck & \RedCross & \RedCross & \RedCross & \RedCross & \RedCross & \RedCross & \GCheck & \GCheck & \RedCross & \RedCross \\
\#3371 & \texttt{getcwd}             & \GCheck & \RedCross & \RedCross & \RedCross & \RedCross & \RedCross & \GCheck & \RedCross & \RedCross & \GCheck & \RedCross \\
\#3372 & \texttt{memfd\_create}      & \GCheck & \GCheck & \RedCross & \RedCross & \GCheck & \RedCross & \RedCross & \GCheck & \RedCross & \RedCross & \RedCross \\
\#3373 & \texttt{pidfd\_open}        & \GCheck & \RedCross & \RedCross & \RedCross & \GCheck & \GCheck & \GCheck & \GCheck & \GCheck & \GCheck & \RedCross \\
\#3374 & \texttt{getsockopt}         & \GCheck & \RedCross & \RedCross & \GCheck & \RedCross & \GCheck & \GCheck & \RedCross & \RedCross & \RedCross & \GCheck \\
\#3376 & \texttt{pidfd\_send\_signal}& \GCheck & \RedCross & \RedCross & \RedCross & \GCheck & \RedCross & \RedCross & \GCheck & \RedCross & \GCheck & \RedCross \\
\#3377 & \texttt{rt\_sigpending}     & \GCheck & \RedCross & \RedCross & \RedCross & \GCheck & \RedCross & \GCheck & \GCheck & \GCheck & \GCheck & \RedCross \\
\#3382 & \texttt{gettimeofday}       & \GCheck & \GCheck & \RedCross & \RedCross & \GCheck & \RedCross & \GCheck & \GCheck & \GCheck & \GCheck & \GCheck \\
\#3384 & \texttt{epoll\_pwait2}      & \GCheck & \RedCross & \RedCross & \RedCross & \RedCross & \RedCross & \GCheck & \RedCross & \RedCross & \GCheck & \GCheck \\
\#3406 & \texttt{fsetxattr} & \RedCross & \RedCross & \RedCross & \RedCross & \RedCross & \GCheck & \RedCross & \RedCross & \RedCross & \RedCross & \RedCross \\
\#3423 & \texttt{fallocate} & \RedCross & \RedCross & \RedCross & \RedCross & \RedCross & \GCheck & \RedCross & \RedCross & \RedCross & \RedCross & \RedCross \\
\#3490 & \texttt{syncfs} & \RedCross & \RedCross & \RedCross & \RedCross & \RedCross & \GCheck & \RedCross & \RedCross & \RedCross & \RedCross & \RedCross \\
\#3521 & \texttt{ioctl} & \RedCross & \RedCross & \RedCross & \RedCross & \RedCross & \GCheck & \RedCross & \RedCross & \RedCross & \RedCross & \RedCross \\
\midrule
\multicolumn{2}{l}{\textbf{Total found}}  & \textbf{18} & \textbf{3} & \textbf{0} &
\textbf{4} & \textbf{12} & \textbf{8} & \textbf{13} & \textbf{12} & \textbf{6} &
\textbf{13} & \textbf{10} \\
\bottomrule
\end{tabular}
\caption{Discoveries by method and model. A check denotes discovery and a cross denotes no discovery.
In the header row, \textbf{SysA.} denotes \ourtool{} with GLM-5.2, \textbf{LTP} denotes the Linux Test Project, \textbf{KS} denotes kselftest, \textbf{gV} denotes gVisor, \textbf{Audit} denotes LLM Audit, and \textbf{Syz} denotes Syzkaller.
\textbf{Pro} and \textbf{Flash} are DeepSeek-V4 variants, and \textbf{M2.5} is MiniMax-M2.5.
\textbf{-Ref.} and \textbf{-Src.} omit specification refinement and Linux source, respectively.}
\label{tab:bug-matrix}
\end{table*}

\begin{table*}[t]
\centering
\footnotesize
\renewcommand{\arraystretch}{1.08}
\setlength{\tabcolsep}{3pt}
\begin{tabular}{@{}p{0.065\textwidth}p{0.53\textwidth}p{\dimexpr0.405\textwidth-4\tabcolsep\relax}@{}}
\toprule
\textbf{ID} & \textbf{Behavior (Linux $\rightarrow$ Asterinas)} &
\textbf{Implementation Root Cause} \\
\midrule
\#3353 &
\texttt{SHARED\_VALIDATE | ANONYMOUS}: \texttt{EINVAL} $\rightarrow$ mapping
created. &
Missing mapping-type validation. \\

\#3355 &
UID $-2$: unsigned conversion $\rightarrow$ \texttt{EINVAL}. &
Negative IDs rejected before ABI-width conversion. \\

\#3356 &
Small buffer: \texttt{ERANGE} $\rightarrow$ truncated success. &
Missing full-path-plus-null size check. \\

\#3357 &
\texttt{S\_IFSOCK}: node created $\rightarrow$ \texttt{EINVAL}. &
Socket-node type classified as unsupported. \\

\#3358 &
\texttt{ARCH\_GET\_FS}: pointer output and return 0 $\rightarrow$ base returned
directly. &
Output value used as the syscall return value. \\

\#3360 &
Null \texttt{siginfo}: \texttt{SIGTERM} delivered $\rightarrow$
\texttt{EPERM}. &
\texttt{si\_code} check applied without \texttt{siginfo}. \\

\#3362 &
About 1.5 seconds remaining: returns 1 $\rightarrow$ returns 2. &
Remaining time always rounded upward. \\

\#3367 &
Unsupported flags: \texttt{EINVAL} $\rightarrow$ silently accepted. &
Flag parsing truncated unknown bits. \\

\#3368 &
Wide \texttt{initval}: 32-bit truncation $\rightarrow$ 64-bit preservation. &
\texttt{initval} modeled with the wrong width. \\

\#3370 &
Null \texttt{optlen}: \texttt{EFAULT} $\rightarrow$ \texttt{EINVAL}. &
Early null check returned the wrong errno. \\

\#3371 &
Path beyond \texttt{PATH\_MAX}: \texttt{ENAMETOOLONG} $\rightarrow$ success. &
No internal \texttt{PATH\_MAX} limit. \\

\#3372 &
Overlength name: \texttt{EINVAL} $\rightarrow$ \texttt{EFAULT}. &
Overlength error was not translated to \texttt{EINVAL}. \\

\#3373 &
PID zero: \texttt{EINVAL} $\rightarrow$ \texttt{ESRCH}. &
Validation used $pid < 0$ instead of $pid \leq 0$. \\

\#3374 &
Short/zero \texttt{optlen}: partial/empty success $\rightarrow$
\texttt{EINVAL}. &
Output helper required the full value length. \\

\#3376 &
Signal zero: successful check $\rightarrow$ \texttt{EINVAL}. &
Zero rejected instead of treated as a null signal. \\

\#3377 &
\texttt{sigsetsize} 0/4: partial success $\rightarrow$ \texttt{EINVAL}. &
Validation used size $\neq 8$ instead of size $> 8$. \\

\#3382 &
Invalid timezone pointer: \texttt{EFAULT} $\rightarrow$ ignored success. &
Second syscall argument omitted by dispatch. \\

\#3384 &
Invalid \texttt{sigsetsize}: \texttt{EINVAL} $\rightarrow$ accepted. &
Sixth argument dropped; size hard-coded to 8. \\
\bottomrule
\end{tabular}
\caption{Semantics and root causes of the 18 confirmed compatibility bugs.
Arrows denote Linux behavior $\rightarrow$ Asterinas behavior.}
\label{tab:bug-semantics}
\end{table*}

\begin{table*}[t]
\centering
\begin{tabular}{lrrrrr}
\toprule
\textbf{Configuration} &
\multicolumn{3}{c}{\textbf{Run-Level Bugs}} &
\textbf{Average Bugs} &
\textbf{Union Bugs} \\
\cmidrule(lr){2-4}
& \textbf{Run 1} & \textbf{Run 2} & \textbf{Run 3} & & \\
\midrule
LLM Audit & 11 & 12 & 12 & $11.7 \pm 0.6$ & 12 \\
Syzkaller & 4 & 7 & 6 & $5.7 \pm 1.5$ & 8 \\
\midrule
\ourtool{} (GLM-5.2)
    & 17 & 17 & 18 & $\mathbf{17.3 \pm 0.6}$ & \textbf{18} \\
DeepSeek-V4-Pro
    & 13 & 10 & 12 & $11.7 \pm 1.5$ & 13 \\
DeepSeek-V4-Flash
    & 11 & 12 & 10 & $11.0 \pm 1.0$ & 12 \\
MiniMax-M2.5
    & 6 & 3 & 4 & $4.3 \pm 1.5$ & 6 \\
\midrule
w/o spec. refinement
    & 10 & 13 & 9 & $10.7 \pm 2.1$ & 13 \\
w/o Linux source
    & 10 & 9 & 10 & $9.7 \pm 0.6$ & 10 \\
w/o structured claims & 12 & 16 & 14 & $14.0 \pm 2.0$ & 16 \\
w/o claim alignment & 16 & 17 & 16 & $16.3 \pm 0.6$ & 17 \\
\bottomrule
\end{tabular}
\caption{Confirmed bugs by configuration and run.
\textbf{Average Bugs} reports the mean per run ($\pm$ sample SD), and
\textbf{Union Bugs} counts distinct bugs across all three runs.}
\label{tab:per-run}
\end{table*}

\begin{table*}[t]
\centering
\begin{tabular}{@{}llp{0.68\textwidth}@{}}
\toprule
\textbf{ID} & \textbf{Routine} & \textbf{Root Cause} \\
\midrule
\#1435 & \texttt{mktime} & Local-time conversion used the caller's \texttt{tm\_gmtoff}. \\
\#1438 & \texttt{glob} & Path construction assumed UTF-8 filenames. \\
\#1439 & \texttt{shmget} & Unchecked addition of header and segment sizes. \\
\#1440 & \texttt{crypt\_sha} & Missing bounds check on the setting prefix. \\
\#1442 & \texttt{crypt} & Key decoding required valid UTF-8. \\
\#1445 & \texttt{crypt\_md5} & Salt slice used the maximum salt length unconditionally. \\
\bottomrule
\end{tabular}
\caption{Bugs found in Redox OS's relibc. \textbf{ID} is the corresponding merge request ID.}
\label{tab:relibc-root-causes}
\end{table*}

\clearpage

\begin{listing*}[tb]
\caption{
  Compatibility-relevant excerpt of the refined Linux specification for
  \texttt{accept4}. The selected claims have been supported by
  system-specific probe executions.
}
\label{code:accept4-linux-spec}
\begin{Verbatim}[breakanywhere]
\PYG{n+nt}{syscall}\PYG{p}{:}\PYG{+w}{ }\PYG{l+lScalar+lScalarPlain}{accept4}
\PYG{n+nt}{number}\PYG{p}{:}\PYG{+w}{ }\PYG{l+lScalar+lScalarPlain}{288}
\PYG{n+nt}{synopsis}\PYG{p}{:}\PYG{+w}{ }\PYG{p+pIndicator}{\PYGZgt{}}
\PYG{+w}{  }\PYG{n+no}{int accept4(int sockfd, struct sockaddr *addr,}
\PYG{+w}{              }\PYG{n+no}{socklen\PYGZus{}t *addrlen, int flags)}

\PYG{n+nt}{errors}\PYG{p}{:}
\PYG{+w}{  }\PYG{n+nt}{EAGAIN}\PYG{p}{:}
\PYG{+w}{    }\PYG{n+nt}{conditions}\PYG{p}{:}
\PYG{+w}{      }\PYG{p+pIndicator}{\PYGZhy{}}\PYG{+w}{ }\PYG{n+nt}{id}\PYG{p}{:}\PYG{+w}{ }\PYG{l+lScalar+lScalarPlain}{error.EAGAIN.nonblocking\PYGZus{}no\PYGZus{}conn}
\PYG{+w}{        }\PYG{n+nt}{when}\PYG{p}{:}\PYG{+w}{ }\PYG{l+s}{\PYGZdq{}O\PYGZus{}NONBLOCK(\PYGZdl{}1)}\PYG{n+nv}{ }\PYG{l+s}{\PYGZam{}\PYGZam{}}\PYG{n+nv}{ }\PYG{l+s}{accept\PYGZus{}queue\PYGZus{}empty(\PYGZdl{}1)\PYGZdq{}}
\PYG{+w}{        }\PYG{n+nt}{check}\PYG{p}{:}\PYG{+w}{ }\PYG{l+s}{\PYGZdq{}no}\PYG{n+nv}{ }\PYG{l+s}{pending}\PYG{n+nv}{ }\PYG{l+s}{connection}\PYG{n+nv}{ }\PYG{l+s}{is}\PYG{n+nv}{ }\PYG{l+s}{available\PYGZdq{}}
\PYG{+w}{        }\PYG{n+nt}{verified}\PYG{p}{:}\PYG{+w}{ }\PYG{l+lScalar+lScalarPlain}{true}
\PYG{+w}{  }\PYG{n+nt}{EBADF}\PYG{p}{:}
\PYG{+w}{    }\PYG{n+nt}{conditions}\PYG{p}{:}
\PYG{+w}{      }\PYG{p+pIndicator}{\PYGZhy{}}\PYG{+w}{ }\PYG{n+nt}{id}\PYG{p}{:}\PYG{+w}{ }\PYG{l+lScalar+lScalarPlain}{error.EBADF.invalid\PYGZus{}fd}
\PYG{+w}{        }\PYG{n+nt}{when}\PYG{p}{:}\PYG{+w}{ }\PYG{l+s}{\PYGZdq{}!is\PYGZus{}open\PYGZus{}fd(\PYGZdl{}1)\PYGZdq{}}
\PYG{+w}{        }\PYG{n+nt}{check}\PYG{p}{:}\PYG{+w}{ }\PYG{l+s}{\PYGZdq{}sockfd}\PYG{n+nv}{ }\PYG{l+s}{is}\PYG{n+nv}{ }\PYG{l+s}{not}\PYG{n+nv}{ }\PYG{l+s}{a}\PYG{n+nv}{ }\PYG{l+s}{valid}\PYG{n+nv}{ }\PYG{l+s}{open}\PYG{n+nv}{ }\PYG{l+s}{file}\PYG{n+nv}{ }\PYG{l+s}{descriptor\PYGZdq{}}
\PYG{+w}{        }\PYG{n+nt}{verified}\PYG{p}{:}\PYG{+w}{ }\PYG{l+lScalar+lScalarPlain}{true}
\PYG{+w}{  }\PYG{n+nt}{EINVAL}\PYG{p}{:}
\PYG{+w}{    }\PYG{n+nt}{conditions}\PYG{p}{:}
\PYG{+w}{      }\PYG{p+pIndicator}{\PYGZhy{}}\PYG{+w}{ }\PYG{n+nt}{id}\PYG{p}{:}\PYG{+w}{ }\PYG{l+lScalar+lScalarPlain}{error.EINVAL.not\PYGZus{}listening}
\PYG{+w}{        }\PYG{n+nt}{when}\PYG{p}{:}\PYG{+w}{ }\PYG{l+s}{\PYGZdq{}!is\PYGZus{}listening\PYGZus{}socket(\PYGZdl{}1)\PYGZdq{}}
\PYG{+w}{        }\PYG{n+nt}{check}\PYG{p}{:}\PYG{+w}{ }\PYG{l+s}{\PYGZdq{}sockfd}\PYG{n+nv}{ }\PYG{l+s}{is}\PYG{n+nv}{ }\PYG{l+s}{not}\PYG{n+nv}{ }\PYG{l+s}{listening}\PYG{n+nv}{ }\PYG{l+s}{for}\PYG{n+nv}{ }\PYG{l+s}{connections\PYGZdq{}}
\PYG{+w}{        }\PYG{n+nt}{verified}\PYG{p}{:}\PYG{+w}{ }\PYG{l+lScalar+lScalarPlain}{true}
\PYG{+w}{      }\PYG{p+pIndicator}{\PYGZhy{}}\PYG{+w}{ }\PYG{n+nt}{id}\PYG{p}{:}\PYG{+w}{ }\PYG{l+lScalar+lScalarPlain}{error.EINVAL.negative\PYGZus{}addrlen}
\PYG{+w}{        }\PYG{n+nt}{when}\PYG{p}{:}\PYG{+w}{ }\PYG{l+s}{\PYGZdq{}addr}\PYG{n+nv}{ }\PYG{l+s}{!=}\PYG{n+nv}{ }\PYG{l+s}{NULL}\PYG{n+nv}{ }\PYG{l+s}{\PYGZam{}\PYGZam{}}\PYG{n+nv}{ }\PYG{l+s}{*\PYGZdl{}3}\PYG{n+nv}{ }\PYG{l+s}{\PYGZlt{}}\PYG{n+nv}{ }\PYG{l+s}{0\PYGZdq{}}
\PYG{+w}{        }\PYG{n+nt}{check}\PYG{p}{:}\PYG{+w}{ }\PYG{l+s}{\PYGZdq{}negative}\PYG{n+nv}{ }\PYG{l+s}{addrlen}\PYG{n+nv}{ }\PYG{l+s}{is}\PYG{n+nv}{ }\PYG{l+s}{rejected\PYGZdq{}}
\PYG{+w}{        }\PYG{n+nt}{verified}\PYG{p}{:}\PYG{+w}{ }\PYG{l+lScalar+lScalarPlain}{true}
\PYG{+w}{      }\PYG{p+pIndicator}{\PYGZhy{}}\PYG{+w}{ }\PYG{n+nt}{id}\PYG{p}{:}\PYG{+w}{ }\PYG{l+lScalar+lScalarPlain}{error.EINVAL.bad\PYGZus{}flags}
\PYG{+w}{        }\PYG{n+nt}{when}\PYG{p}{:}\PYG{+w}{ }\PYG{l+s}{\PYGZdq{}(\PYGZdl{}4}\PYG{n+nv}{ }\PYG{l+s}{\PYGZam{}}\PYG{n+nv}{ }\PYG{l+s}{\PYGZti{}(SOCK\PYGZus{}CLOEXEC}\PYG{n+nv}{ }\PYG{l+s}{|}\PYG{n+nv}{ }\PYG{l+s}{SOCK\PYGZus{}NONBLOCK))}\PYG{n+nv}{ }\PYG{l+s}{!=}\PYG{n+nv}{ }\PYG{l+s}{0\PYGZdq{}}
\PYG{+w}{        }\PYG{n+nt}{check}\PYG{p}{:}\PYG{+w}{ }\PYG{l+s}{\PYGZdq{}unsupported}\PYG{n+nv}{ }\PYG{l+s}{flag}\PYG{n+nv}{ }\PYG{l+s}{bits}\PYG{n+nv}{ }\PYG{l+s}{are}\PYG{n+nv}{ }\PYG{l+s}{rejected\PYGZdq{}}
\PYG{+w}{        }\PYG{n+nt}{verified}\PYG{p}{:}\PYG{+w}{ }\PYG{l+lScalar+lScalarPlain}{true}
\PYG{+w}{  }\PYG{n+nt}{ENOTSOCK}\PYG{p}{:}
\PYG{+w}{    }\PYG{n+nt}{conditions}\PYG{p}{:}
\PYG{+w}{      }\PYG{p+pIndicator}{\PYGZhy{}}\PYG{+w}{ }\PYG{n+nt}{id}\PYG{p}{:}\PYG{+w}{ }\PYG{l+lScalar+lScalarPlain}{error.ENOTSOCK.not\PYGZus{}socket}
\PYG{+w}{        }\PYG{n+nt}{when}\PYG{p}{:}\PYG{+w}{ }\PYG{l+s}{\PYGZdq{}!is\PYGZus{}socket(\PYGZdl{}1)\PYGZdq{}}
\PYG{+w}{        }\PYG{n+nt}{check}\PYG{p}{:}\PYG{+w}{ }\PYG{l+s}{\PYGZdq{}sockfd}\PYG{n+nv}{ }\PYG{l+s}{does}\PYG{n+nv}{ }\PYG{l+s}{not}\PYG{n+nv}{ }\PYG{l+s}{refer}\PYG{n+nv}{ }\PYG{l+s}{to}\PYG{n+nv}{ }\PYG{l+s}{a}\PYG{n+nv}{ }\PYG{l+s}{socket\PYGZdq{}}
\PYG{+w}{        }\PYG{n+nt}{verified}\PYG{p}{:}\PYG{+w}{ }\PYG{l+lScalar+lScalarPlain}{true}

\PYG{n+nt}{behavior}\PYG{p}{:}
\PYG{+w}{  }\PYG{p+pIndicator}{\PYGZhy{}}\PYG{+w}{ }\PYG{n+nt}{id}\PYG{p}{:}\PYG{+w}{ }\PYG{l+lScalar+lScalarPlain}{behavior.creates\PYGZus{}new\PYGZus{}socket}
\PYG{+w}{    }\PYG{n+nt}{when}\PYG{p}{:}\PYG{+w}{ }\PYG{l+s}{\PYGZdq{}a}\PYG{n+nv}{ }\PYG{l+s}{pending}\PYG{n+nv}{ }\PYG{l+s}{connection}\PYG{n+nv}{ }\PYG{l+s}{is}\PYG{n+nv}{ }\PYG{l+s}{accepted\PYGZdq{}}
\PYG{+w}{    }\PYG{n+nt}{result}\PYG{p}{:}\PYG{+w}{ }\PYG{l+s}{\PYGZdq{}return}\PYG{n+nv}{ }\PYG{l+s}{a}\PYG{n+nv}{ }\PYG{l+s}{new}\PYG{n+nv}{ }\PYG{l+s}{connected}\PYG{n+nv}{ }\PYG{l+s}{socket}\PYG{n+nv}{ }\PYG{l+s}{descriptor\PYGZdq{}}
\PYG{+w}{    }\PYG{n+nt}{verified}\PYG{p}{:}\PYG{+w}{ }\PYG{l+lScalar+lScalarPlain}{true}
\PYG{+w}{  }\PYG{p+pIndicator}{\PYGZhy{}}\PYG{+w}{ }\PYG{n+nt}{id}\PYG{p}{:}\PYG{+w}{ }\PYG{l+lScalar+lScalarPlain}{behavior.blocking\PYGZus{}wait}
\PYG{+w}{    }\PYG{n+nt}{when}\PYG{p}{:}\PYG{+w}{ }\PYG{l+s}{\PYGZdq{}is\PYGZus{}blocking(\PYGZdl{}1)}\PYG{n+nv}{ }\PYG{l+s}{\PYGZam{}\PYGZam{}}\PYG{n+nv}{ }\PYG{l+s}{accept\PYGZus{}queue\PYGZus{}empty(\PYGZdl{}1)\PYGZdq{}}
\PYG{+w}{    }\PYG{n+nt}{result}\PYG{p}{:}\PYG{+w}{ }\PYG{l+s}{\PYGZdq{}block}\PYG{n+nv}{ }\PYG{l+s}{until}\PYG{n+nv}{ }\PYG{l+s}{a}\PYG{n+nv}{ }\PYG{l+s}{connection}\PYG{n+nv}{ }\PYG{l+s}{becomes}\PYG{n+nv}{ }\PYG{l+s}{available\PYGZdq{}}
\PYG{+w}{    }\PYG{n+nt}{verified}\PYG{p}{:}\PYG{+w}{ }\PYG{l+lScalar+lScalarPlain}{true}
\end{Verbatim}
\end{listing*}

\begin{listing*}[tb]
\caption{
  Compatibility-relevant excerpt of the refined Asterinas specification
  for \texttt{accept4}. The selected shared behaviors align with their
  validated Linux counterparts, while no claim rejects unsupported flag
  bits.
}
\label{code:accept4-asterinas-spec}
\begin{Verbatim}[breakanywhere]
\PYG{n+nt}{syscall}\PYG{p}{:}\PYG{+w}{ }\PYG{l+lScalar+lScalarPlain}{accept4}
\PYG{n+nt}{number}\PYG{p}{:}\PYG{+w}{ }\PYG{l+lScalar+lScalarPlain}{288}
\PYG{n+nt}{synopsis}\PYG{p}{:}\PYG{+w}{ }\PYG{p+pIndicator}{\PYGZgt{}}
\PYG{+w}{  }\PYG{n+no}{int accept4(int sockfd, struct sockaddr *addr,}
\PYG{+w}{              }\PYG{n+no}{socklen\PYGZus{}t *addrlen, int flags)}

\PYG{n+nt}{errors}\PYG{p}{:}
\PYG{+w}{  }\PYG{n+nt}{EAGAIN}\PYG{p}{:}
\PYG{+w}{    }\PYG{n+nt}{conditions}\PYG{p}{:}
\PYG{+w}{      }\PYG{p+pIndicator}{\PYGZhy{}}\PYG{+w}{ }\PYG{n+nt}{id}\PYG{p}{:}\PYG{+w}{ }\PYG{l+lScalar+lScalarPlain}{error.EAGAIN.nonblocking\PYGZus{}no\PYGZus{}conn}
\PYG{+w}{        }\PYG{n+nt}{when}\PYG{p}{:}\PYG{+w}{ }\PYG{l+s}{\PYGZdq{}O\PYGZus{}NONBLOCK(\PYGZdl{}1)}\PYG{n+nv}{ }\PYG{l+s}{\PYGZam{}\PYGZam{}}\PYG{n+nv}{ }\PYG{l+s}{accept\PYGZus{}queue\PYGZus{}empty(\PYGZdl{}1)\PYGZdq{}}
\PYG{+w}{        }\PYG{n+nt}{check}\PYG{p}{:}\PYG{+w}{ }\PYG{l+s}{\PYGZdq{}no}\PYG{n+nv}{ }\PYG{l+s}{pending}\PYG{n+nv}{ }\PYG{l+s}{connection}\PYG{n+nv}{ }\PYG{l+s}{is}\PYG{n+nv}{ }\PYG{l+s}{available\PYGZdq{}}
\PYG{+w}{        }\PYG{n+nt}{verified}\PYG{p}{:}\PYG{+w}{ }\PYG{l+lScalar+lScalarPlain}{true}
\PYG{+w}{  }\PYG{n+nt}{EBADF}\PYG{p}{:}
\PYG{+w}{    }\PYG{n+nt}{conditions}\PYG{p}{:}
\PYG{+w}{      }\PYG{p+pIndicator}{\PYGZhy{}}\PYG{+w}{ }\PYG{n+nt}{id}\PYG{p}{:}\PYG{+w}{ }\PYG{l+lScalar+lScalarPlain}{error.EBADF.invalid\PYGZus{}fd}
\PYG{+w}{        }\PYG{n+nt}{when}\PYG{p}{:}\PYG{+w}{ }\PYG{l+s}{\PYGZdq{}!is\PYGZus{}open\PYGZus{}fd(\PYGZdl{}1)\PYGZdq{}}
\PYG{+w}{        }\PYG{n+nt}{check}\PYG{p}{:}\PYG{+w}{ }\PYG{l+s}{\PYGZdq{}sockfd}\PYG{n+nv}{ }\PYG{l+s}{is}\PYG{n+nv}{ }\PYG{l+s}{not}\PYG{n+nv}{ }\PYG{l+s}{a}\PYG{n+nv}{ }\PYG{l+s}{valid}\PYG{n+nv}{ }\PYG{l+s}{open}\PYG{n+nv}{ }\PYG{l+s}{file}\PYG{n+nv}{ }\PYG{l+s}{descriptor\PYGZdq{}}
\PYG{+w}{        }\PYG{n+nt}{verified}\PYG{p}{:}\PYG{+w}{ }\PYG{l+lScalar+lScalarPlain}{true}
\PYG{+w}{  }\PYG{n+nt}{EINVAL}\PYG{p}{:}
\PYG{+w}{    }\PYG{n+nt}{conditions}\PYG{p}{:}
\PYG{+w}{      }\PYG{p+pIndicator}{\PYGZhy{}}\PYG{+w}{ }\PYG{n+nt}{id}\PYG{p}{:}\PYG{+w}{ }\PYG{l+lScalar+lScalarPlain}{error.EINVAL.not\PYGZus{}listening}
\PYG{+w}{        }\PYG{n+nt}{when}\PYG{p}{:}\PYG{+w}{ }\PYG{l+s}{\PYGZdq{}!is\PYGZus{}listening\PYGZus{}socket(\PYGZdl{}1)\PYGZdq{}}
\PYG{+w}{        }\PYG{n+nt}{check}\PYG{p}{:}\PYG{+w}{ }\PYG{l+s}{\PYGZdq{}sockfd}\PYG{n+nv}{ }\PYG{l+s}{is}\PYG{n+nv}{ }\PYG{l+s}{not}\PYG{n+nv}{ }\PYG{l+s}{listening}\PYG{n+nv}{ }\PYG{l+s}{for}\PYG{n+nv}{ }\PYG{l+s}{connections\PYGZdq{}}
\PYG{+w}{        }\PYG{n+nt}{verified}\PYG{p}{:}\PYG{+w}{ }\PYG{l+lScalar+lScalarPlain}{true}
\PYG{+w}{      }\PYG{p+pIndicator}{\PYGZhy{}}\PYG{+w}{ }\PYG{n+nt}{id}\PYG{p}{:}\PYG{+w}{ }\PYG{l+lScalar+lScalarPlain}{error.EINVAL.negative\PYGZus{}addrlen}
\PYG{+w}{        }\PYG{n+nt}{when}\PYG{p}{:}\PYG{+w}{ }\PYG{l+s}{\PYGZdq{}addr}\PYG{n+nv}{ }\PYG{l+s}{!=}\PYG{n+nv}{ }\PYG{l+s}{NULL}\PYG{n+nv}{ }\PYG{l+s}{\PYGZam{}\PYGZam{}}\PYG{n+nv}{ }\PYG{l+s}{*\PYGZdl{}3}\PYG{n+nv}{ }\PYG{l+s}{\PYGZlt{}}\PYG{n+nv}{ }\PYG{l+s}{0\PYGZdq{}}
\PYG{+w}{        }\PYG{n+nt}{check}\PYG{p}{:}\PYG{+w}{ }\PYG{l+s}{\PYGZdq{}negative}\PYG{n+nv}{ }\PYG{l+s}{addrlen}\PYG{n+nv}{ }\PYG{l+s}{is}\PYG{n+nv}{ }\PYG{l+s}{rejected\PYGZdq{}}
\PYG{+w}{        }\PYG{n+nt}{verified}\PYG{p}{:}\PYG{+w}{ }\PYG{l+lScalar+lScalarPlain}{true}
\PYG{+w}{  }\PYG{n+nt}{ENOTSOCK}\PYG{p}{:}
\PYG{+w}{    }\PYG{n+nt}{conditions}\PYG{p}{:}
\PYG{+w}{      }\PYG{p+pIndicator}{\PYGZhy{}}\PYG{+w}{ }\PYG{n+nt}{id}\PYG{p}{:}\PYG{+w}{ }\PYG{l+lScalar+lScalarPlain}{error.ENOTSOCK.not\PYGZus{}socket}
\PYG{+w}{        }\PYG{n+nt}{when}\PYG{p}{:}\PYG{+w}{ }\PYG{l+s}{\PYGZdq{}!is\PYGZus{}socket(\PYGZdl{}1)\PYGZdq{}}
\PYG{+w}{        }\PYG{n+nt}{check}\PYG{p}{:}\PYG{+w}{ }\PYG{l+s}{\PYGZdq{}sockfd}\PYG{n+nv}{ }\PYG{l+s}{does}\PYG{n+nv}{ }\PYG{l+s}{not}\PYG{n+nv}{ }\PYG{l+s}{refer}\PYG{n+nv}{ }\PYG{l+s}{to}\PYG{n+nv}{ }\PYG{l+s}{a}\PYG{n+nv}{ }\PYG{l+s}{socket\PYGZdq{}}
\PYG{+w}{        }\PYG{n+nt}{verified}\PYG{p}{:}\PYG{+w}{ }\PYG{l+lScalar+lScalarPlain}{true}

\PYG{n+nt}{behavior}\PYG{p}{:}
\PYG{+w}{  }\PYG{p+pIndicator}{\PYGZhy{}}\PYG{+w}{ }\PYG{n+nt}{id}\PYG{p}{:}\PYG{+w}{ }\PYG{l+lScalar+lScalarPlain}{behavior.creates\PYGZus{}new\PYGZus{}socket}
\PYG{+w}{    }\PYG{n+nt}{when}\PYG{p}{:}\PYG{+w}{ }\PYG{l+s}{\PYGZdq{}a}\PYG{n+nv}{ }\PYG{l+s}{pending}\PYG{n+nv}{ }\PYG{l+s}{connection}\PYG{n+nv}{ }\PYG{l+s}{is}\PYG{n+nv}{ }\PYG{l+s}{accepted\PYGZdq{}}
\PYG{+w}{    }\PYG{n+nt}{result}\PYG{p}{:}\PYG{+w}{ }\PYG{l+s}{\PYGZdq{}return}\PYG{n+nv}{ }\PYG{l+s}{a}\PYG{n+nv}{ }\PYG{l+s}{new}\PYG{n+nv}{ }\PYG{l+s}{connected}\PYG{n+nv}{ }\PYG{l+s}{socket}\PYG{n+nv}{ }\PYG{l+s}{descriptor\PYGZdq{}}
\PYG{+w}{    }\PYG{n+nt}{verified}\PYG{p}{:}\PYG{+w}{ }\PYG{l+lScalar+lScalarPlain}{true}
\PYG{+w}{  }\PYG{p+pIndicator}{\PYGZhy{}}\PYG{+w}{ }\PYG{n+nt}{id}\PYG{p}{:}\PYG{+w}{ }\PYG{l+lScalar+lScalarPlain}{behavior.blocking\PYGZus{}wait}
\PYG{+w}{    }\PYG{n+nt}{when}\PYG{p}{:}\PYG{+w}{ }\PYG{l+s}{\PYGZdq{}is\PYGZus{}blocking(\PYGZdl{}1)}\PYG{n+nv}{ }\PYG{l+s}{\PYGZam{}\PYGZam{}}\PYG{n+nv}{ }\PYG{l+s}{accept\PYGZus{}queue\PYGZus{}empty(\PYGZdl{}1)\PYGZdq{}}
\PYG{+w}{    }\PYG{n+nt}{result}\PYG{p}{:}\PYG{+w}{ }\PYG{l+s}{\PYGZdq{}block}\PYG{n+nv}{ }\PYG{l+s}{until}\PYG{n+nv}{ }\PYG{l+s}{a}\PYG{n+nv}{ }\PYG{l+s}{connection}\PYG{n+nv}{ }\PYG{l+s}{becomes}\PYG{n+nv}{ }\PYG{l+s}{available\PYGZdq{}}
\PYG{+w}{    }\PYG{n+nt}{verified}\PYG{p}{:}\PYG{+w}{ }\PYG{l+lScalar+lScalarPlain}{true}
\end{Verbatim}
\end{listing*}

\begin{listing*}[tb]
\caption{
  Normalized specification diff for the selected \texttt{accept4} claims.
  Seven claims match across the two systems. The Linux-only flag claim is a
  candidate difference at this stage and requires cross-system execution
  before it can be reported.
}
\label{code:accept4-diff}
\begin{Verbatim}[breakanywhere]
\PYG{n+nt}{syscall}\PYG{p}{:}\PYG{+w}{ }\PYG{l+lScalar+lScalarPlain}{accept4}
\PYG{n+nt}{left\PYGZus{}source}\PYG{p}{:}\PYG{+w}{ }\PYG{l+lScalar+lScalarPlain}{linux}
\PYG{n+nt}{right\PYGZus{}source}\PYG{p}{:}\PYG{+w}{ }\PYG{l+lScalar+lScalarPlain}{asterinas}

\PYG{n+nt}{summary}\PYG{p}{:}
\PYG{+w}{  }\PYG{n+nt}{match}\PYG{p}{:}\PYG{+w}{ }\PYG{l+lScalar+lScalarPlain}{7}
\PYG{+w}{  }\PYG{n+nt}{mismatch}\PYG{p}{:}\PYG{+w}{ }\PYG{l+lScalar+lScalarPlain}{0}
\PYG{+w}{  }\PYG{n+nt}{only\PYGZus{}left}\PYG{p}{:}\PYG{+w}{ }\PYG{l+lScalar+lScalarPlain}{1}
\PYG{+w}{  }\PYG{n+nt}{only\PYGZus{}right}\PYG{p}{:}\PYG{+w}{ }\PYG{l+lScalar+lScalarPlain}{0}

\PYG{n+nt}{match}\PYG{p}{:}
\PYG{+w}{  }\PYG{p+pIndicator}{\PYGZhy{}}\PYG{+w}{ }\PYG{n+nt}{id}\PYG{p}{:}\PYG{+w}{ }\PYG{l+lScalar+lScalarPlain}{behavior.blocking\PYGZus{}wait}
\PYG{+w}{    }\PYG{n+nt}{path}\PYG{p}{:}\PYG{+w}{ }\PYG{l+lScalar+lScalarPlain}{behavior}
\PYG{+w}{  }\PYG{p+pIndicator}{\PYGZhy{}}\PYG{+w}{ }\PYG{n+nt}{id}\PYG{p}{:}\PYG{+w}{ }\PYG{l+lScalar+lScalarPlain}{behavior.creates\PYGZus{}new\PYGZus{}socket}
\PYG{+w}{    }\PYG{n+nt}{path}\PYG{p}{:}\PYG{+w}{ }\PYG{l+lScalar+lScalarPlain}{behavior}
\PYG{+w}{  }\PYG{p+pIndicator}{\PYGZhy{}}\PYG{+w}{ }\PYG{n+nt}{id}\PYG{p}{:}\PYG{+w}{ }\PYG{l+lScalar+lScalarPlain}{error.EAGAIN.nonblocking\PYGZus{}no\PYGZus{}conn}
\PYG{+w}{    }\PYG{n+nt}{path}\PYG{p}{:}\PYG{+w}{ }\PYG{l+lScalar+lScalarPlain}{errors.EAGAIN.conditions}
\PYG{+w}{  }\PYG{p+pIndicator}{\PYGZhy{}}\PYG{+w}{ }\PYG{n+nt}{id}\PYG{p}{:}\PYG{+w}{ }\PYG{l+lScalar+lScalarPlain}{error.EBADF.invalid\PYGZus{}fd}
\PYG{+w}{    }\PYG{n+nt}{path}\PYG{p}{:}\PYG{+w}{ }\PYG{l+lScalar+lScalarPlain}{errors.EBADF.conditions}
\PYG{+w}{  }\PYG{p+pIndicator}{\PYGZhy{}}\PYG{+w}{ }\PYG{n+nt}{id}\PYG{p}{:}\PYG{+w}{ }\PYG{l+lScalar+lScalarPlain}{error.EINVAL.negative\PYGZus{}addrlen}
\PYG{+w}{    }\PYG{n+nt}{path}\PYG{p}{:}\PYG{+w}{ }\PYG{l+lScalar+lScalarPlain}{errors.EINVAL.conditions}
\PYG{+w}{  }\PYG{p+pIndicator}{\PYGZhy{}}\PYG{+w}{ }\PYG{n+nt}{id}\PYG{p}{:}\PYG{+w}{ }\PYG{l+lScalar+lScalarPlain}{error.EINVAL.not\PYGZus{}listening}
\PYG{+w}{    }\PYG{n+nt}{path}\PYG{p}{:}\PYG{+w}{ }\PYG{l+lScalar+lScalarPlain}{errors.EINVAL.conditions}
\PYG{+w}{  }\PYG{p+pIndicator}{\PYGZhy{}}\PYG{+w}{ }\PYG{n+nt}{id}\PYG{p}{:}\PYG{+w}{ }\PYG{l+lScalar+lScalarPlain}{error.ENOTSOCK.not\PYGZus{}socket}
\PYG{+w}{    }\PYG{n+nt}{path}\PYG{p}{:}\PYG{+w}{ }\PYG{l+lScalar+lScalarPlain}{errors.ENOTSOCK.conditions}

\PYG{n+nt}{only\PYGZus{}left}\PYG{p}{:}
\PYG{+w}{  }\PYG{p+pIndicator}{\PYGZhy{}}\PYG{+w}{ }\PYG{n+nt}{id}\PYG{p}{:}\PYG{+w}{ }\PYG{l+lScalar+lScalarPlain}{error.EINVAL.bad\PYGZus{}flags}
\PYG{+w}{    }\PYG{n+nt}{path}\PYG{p}{:}\PYG{+w}{ }\PYG{l+lScalar+lScalarPlain}{errors.EINVAL.conditions}
\PYG{+w}{    }\PYG{n+nt}{entry}\PYG{p}{:}
\PYG{+w}{      }\PYG{n+nt}{when}\PYG{p}{:}\PYG{+w}{ }\PYG{l+s}{\PYGZdq{}(\PYGZdl{}4}\PYG{n+nv}{ }\PYG{l+s}{\PYGZam{}}\PYG{n+nv}{ }\PYG{l+s}{\PYGZti{}(SOCK\PYGZus{}CLOEXEC}\PYG{n+nv}{ }\PYG{l+s}{|}\PYG{n+nv}{ }\PYG{l+s}{SOCK\PYGZus{}NONBLOCK))}\PYG{n+nv}{ }\PYG{l+s}{!=}\PYG{n+nv}{ }\PYG{l+s}{0\PYGZdq{}}
\PYG{+w}{      }\PYG{n+nt}{check}\PYG{p}{:}\PYG{+w}{ }\PYG{l+s}{\PYGZdq{}unsupported}\PYG{n+nv}{ }\PYG{l+s}{flag}\PYG{n+nv}{ }\PYG{l+s}{bits}\PYG{n+nv}{ }\PYG{l+s}{are}\PYG{n+nv}{ }\PYG{l+s}{rejected\PYGZdq{}}
\PYG{+w}{      }\PYG{n+nt}{verified}\PYG{p}{:}\PYG{+w}{ }\PYG{l+lScalar+lScalarPlain}{true}

\PYG{n+nt}{only\PYGZus{}right}\PYG{p}{:}\PYG{+w}{ }\PYG{p+pIndicator}{[]}
\end{Verbatim}
\end{listing*}

\begin{listing*}[tb]
\caption{
  Difference-validation probe for \texttt{accept4}, Part I: socket setup and
  establishment of a pending connection.
}
\label{code:probe-accept4-setup}
\begin{Verbatim}
\PYG{c+cp}{\PYGZsh{}define \PYGZus{}GNU\PYGZus{}SOURCE}
\PYG{c+cp}{\PYGZsh{}include}\PYG{+w}{ }\PYG{c+cpf}{\PYGZlt{}stdio.h\PYGZgt{}}
\PYG{c+cp}{\PYGZsh{}include}\PYG{+w}{ }\PYG{c+cpf}{\PYGZlt{}stdlib.h\PYGZgt{}}
\PYG{c+cp}{\PYGZsh{}include}\PYG{+w}{ }\PYG{c+cpf}{\PYGZlt{}string.h\PYGZgt{}}
\PYG{c+cp}{\PYGZsh{}include}\PYG{+w}{ }\PYG{c+cpf}{\PYGZlt{}errno.h\PYGZgt{}}
\PYG{c+cp}{\PYGZsh{}include}\PYG{+w}{ }\PYG{c+cpf}{\PYGZlt{}unistd.h\PYGZgt{}}
\PYG{c+cp}{\PYGZsh{}include}\PYG{+w}{ }\PYG{c+cpf}{\PYGZlt{}sys/socket.h\PYGZgt{}}
\PYG{c+cp}{\PYGZsh{}include}\PYG{+w}{ }\PYG{c+cpf}{\PYGZlt{}sys/types.h\PYGZgt{}}
\PYG{c+cp}{\PYGZsh{}include}\PYG{+w}{ }\PYG{c+cpf}{\PYGZlt{}netinet/in.h\PYGZgt{}}
\PYG{c+cp}{\PYGZsh{}include}\PYG{+w}{ }\PYG{c+cpf}{\PYGZlt{}arpa/inet.h\PYGZgt{}}
\PYG{c+cp}{\PYGZsh{}include}\PYG{+w}{ }\PYG{c+cpf}{\PYGZlt{}fcntl.h\PYGZgt{}}

\PYG{k+kt}{int}\PYG{+w}{ }\PYG{n+nf}{main}\PYG{p}{(}\PYG{k+kt}{void}\PYG{p}{)}\PYG{+w}{ }\PYG{p}{\PYGZob{}}
\PYG{+w}{    }\PYG{k+kt}{int}\PYG{+w}{ }\PYG{n}{srv}\PYG{+w}{ }\PYG{o}{=}\PYG{+w}{ }\PYG{n}{socket}\PYG{p}{(}\PYG{n}{AF\PYGZus{}INET}\PYG{p}{,}\PYG{+w}{ }\PYG{n}{SOCK\PYGZus{}STREAM}\PYG{p}{,}\PYG{+w}{ }\PYG{l+m+mi}{0}\PYG{p}{);}
\PYG{+w}{    }\PYG{k}{if}\PYG{+w}{ }\PYG{p}{(}\PYG{n}{srv}\PYG{+w}{ }\PYG{o}{\PYGZlt{}}\PYG{+w}{ }\PYG{l+m+mi}{0}\PYG{p}{)}\PYG{+w}{ }\PYG{p}{\PYGZob{}}
\PYG{+w}{        }\PYG{n}{printf}\PYG{p}{(}\PYG{l+s}{\PYGZdq{}SKIP: cannot create socket: \PYGZpc{}s}\PYG{l+s+se}{\PYGZbs{}n}\PYG{l+s}{\PYGZdq{}}\PYG{p}{,}\PYG{+w}{ }\PYG{n}{strerror}\PYG{p}{(}\PYG{n}{errno}\PYG{p}{));}
\PYG{+w}{        }\PYG{k}{return}\PYG{+w}{ }\PYG{l+m+mi}{1}\PYG{p}{;}
\PYG{+w}{    }\PYG{p}{\PYGZcb{}}

\PYG{+w}{    }\PYG{k+kt}{int}\PYG{+w}{ }\PYG{n}{opt}\PYG{+w}{ }\PYG{o}{=}\PYG{+w}{ }\PYG{l+m+mi}{1}\PYG{p}{;}
\PYG{+w}{    }\PYG{n}{setsockopt}\PYG{p}{(}\PYG{n}{srv}\PYG{p}{,}\PYG{+w}{ }\PYG{n}{SOL\PYGZus{}SOCKET}\PYG{p}{,}\PYG{+w}{ }\PYG{n}{SO\PYGZus{}REUSEADDR}\PYG{p}{,}\PYG{+w}{ }\PYG{o}{\PYGZam{}}\PYG{n}{opt}\PYG{p}{,}\PYG{+w}{ }\PYG{k}{sizeof}\PYG{p}{(}\PYG{n}{opt}\PYG{p}{));}

\PYG{+w}{    }\PYG{k}{struct}\PYG{+w}{ }\PYG{n+nc}{sockaddr\PYGZus{}in}\PYG{+w}{ }\PYG{n}{addr}\PYG{p}{;}
\PYG{+w}{    }\PYG{n}{memset}\PYG{p}{(}\PYG{o}{\PYGZam{}}\PYG{n}{addr}\PYG{p}{,}\PYG{+w}{ }\PYG{l+m+mi}{0}\PYG{p}{,}\PYG{+w}{ }\PYG{k}{sizeof}\PYG{p}{(}\PYG{n}{addr}\PYG{p}{));}
\PYG{+w}{    }\PYG{n}{addr}\PYG{p}{.}\PYG{n}{sin\PYGZus{}family}\PYG{+w}{ }\PYG{o}{=}\PYG{+w}{ }\PYG{n}{AF\PYGZus{}INET}\PYG{p}{;}
\PYG{+w}{    }\PYG{n}{addr}\PYG{p}{.}\PYG{n}{sin\PYGZus{}addr}\PYG{p}{.}\PYG{n}{s\PYGZus{}addr}\PYG{+w}{ }\PYG{o}{=}\PYG{+w}{ }\PYG{n}{htonl}\PYG{p}{(}\PYG{n}{INADDR\PYGZus{}LOOPBACK}\PYG{p}{);}
\PYG{+w}{    }\PYG{n}{addr}\PYG{p}{.}\PYG{n}{sin\PYGZus{}port}\PYG{+w}{ }\PYG{o}{=}\PYG{+w}{ }\PYG{l+m+mi}{0}\PYG{p}{;}

\PYG{+w}{    }\PYG{k}{if}\PYG{+w}{ }\PYG{p}{(}\PYG{n}{bind}\PYG{p}{(}\PYG{n}{srv}\PYG{p}{,}\PYG{+w}{ }\PYG{p}{(}\PYG{k}{struct}\PYG{+w}{ }\PYG{n+nc}{sockaddr}\PYG{+w}{ }\PYG{o}{*}\PYG{p}{)}\PYG{o}{\PYGZam{}}\PYG{n}{addr}\PYG{p}{,}\PYG{+w}{ }\PYG{k}{sizeof}\PYG{p}{(}\PYG{n}{addr}\PYG{p}{))}\PYG{+w}{ }\PYG{o}{\PYGZlt{}}\PYG{+w}{ }\PYG{l+m+mi}{0}\PYG{p}{)}\PYG{+w}{ }\PYG{p}{\PYGZob{}}
\PYG{+w}{        }\PYG{n}{printf}\PYG{p}{(}\PYG{l+s}{\PYGZdq{}SKIP: bind failed: \PYGZpc{}s}\PYG{l+s+se}{\PYGZbs{}n}\PYG{l+s}{\PYGZdq{}}\PYG{p}{,}\PYG{+w}{ }\PYG{n}{strerror}\PYG{p}{(}\PYG{n}{errno}\PYG{p}{));}
\PYG{+w}{        }\PYG{n}{close}\PYG{p}{(}\PYG{n}{srv}\PYG{p}{);}
\PYG{+w}{        }\PYG{k}{return}\PYG{+w}{ }\PYG{l+m+mi}{1}\PYG{p}{;}
\PYG{+w}{    }\PYG{p}{\PYGZcb{}}
\PYG{+w}{    }\PYG{k}{if}\PYG{+w}{ }\PYG{p}{(}\PYG{n}{listen}\PYG{p}{(}\PYG{n}{srv}\PYG{p}{,}\PYG{+w}{ }\PYG{l+m+mi}{5}\PYG{p}{)}\PYG{+w}{ }\PYG{o}{\PYGZlt{}}\PYG{+w}{ }\PYG{l+m+mi}{0}\PYG{p}{)}\PYG{+w}{ }\PYG{p}{\PYGZob{}}
\PYG{+w}{        }\PYG{n}{printf}\PYG{p}{(}\PYG{l+s}{\PYGZdq{}SKIP: listen failed: \PYGZpc{}s}\PYG{l+s+se}{\PYGZbs{}n}\PYG{l+s}{\PYGZdq{}}\PYG{p}{,}\PYG{+w}{ }\PYG{n}{strerror}\PYG{p}{(}\PYG{n}{errno}\PYG{p}{));}
\PYG{+w}{        }\PYG{n}{close}\PYG{p}{(}\PYG{n}{srv}\PYG{p}{);}
\PYG{+w}{        }\PYG{k}{return}\PYG{+w}{ }\PYG{l+m+mi}{1}\PYG{p}{;}
\PYG{+w}{    }\PYG{p}{\PYGZcb{}}
\end{Verbatim}
\end{listing*}

\begin{listing*}[tb]
\caption{
  Difference-validation probe for \texttt{accept4}, Part II: invocation with
  the unsupported flag value \texttt{0x1} and classification of the observed
  Linux or Asterinas behavior.
}
\label{code:probe-accept4-verdict}
\begin{Verbatim}[firstnumber=39]

\PYG{+w}{    }\PYG{k+kt}{socklen\PYGZus{}t}\PYG{+w}{ }\PYG{n}{len}\PYG{+w}{ }\PYG{o}{=}\PYG{+w}{ }\PYG{k}{sizeof}\PYG{p}{(}\PYG{n}{addr}\PYG{p}{);}
\PYG{+w}{    }\PYG{n}{getsockname}\PYG{p}{(}\PYG{n}{srv}\PYG{p}{,}\PYG{+w}{ }\PYG{p}{(}\PYG{k}{struct}\PYG{+w}{ }\PYG{n+nc}{sockaddr}\PYG{+w}{ }\PYG{o}{*}\PYG{p}{)}\PYG{o}{\PYGZam{}}\PYG{n}{addr}\PYG{p}{,}\PYG{+w}{ }\PYG{o}{\PYGZam{}}\PYG{n}{len}\PYG{p}{);}

\PYG{+w}{    }\PYG{k+kt}{int}\PYG{+w}{ }\PYG{n}{cli}\PYG{+w}{ }\PYG{o}{=}\PYG{+w}{ }\PYG{n}{socket}\PYG{p}{(}\PYG{n}{AF\PYGZus{}INET}\PYG{p}{,}\PYG{+w}{ }\PYG{n}{SOCK\PYGZus{}STREAM}\PYG{p}{,}\PYG{+w}{ }\PYG{l+m+mi}{0}\PYG{p}{);}
\PYG{+w}{    }\PYG{k}{if}\PYG{+w}{ }\PYG{p}{(}\PYG{n}{cli}\PYG{+w}{ }\PYG{o}{\PYGZlt{}}\PYG{+w}{ }\PYG{l+m+mi}{0}\PYG{p}{)}\PYG{+w}{ }\PYG{p}{\PYGZob{}}
\PYG{+w}{        }\PYG{n}{printf}\PYG{p}{(}\PYG{l+s}{\PYGZdq{}SKIP: cannot create client socket: \PYGZpc{}s}\PYG{l+s+se}{\PYGZbs{}n}\PYG{l+s}{\PYGZdq{}}\PYG{p}{,}\PYG{+w}{ }\PYG{n}{strerror}\PYG{p}{(}\PYG{n}{errno}\PYG{p}{));}
\PYG{+w}{        }\PYG{n}{close}\PYG{p}{(}\PYG{n}{srv}\PYG{p}{);}
\PYG{+w}{        }\PYG{k}{return}\PYG{+w}{ }\PYG{l+m+mi}{1}\PYG{p}{;}
\PYG{+w}{    }\PYG{p}{\PYGZcb{}}
\PYG{+w}{    }\PYG{k}{if}\PYG{+w}{ }\PYG{p}{(}\PYG{n}{connect}\PYG{p}{(}\PYG{n}{cli}\PYG{p}{,}\PYG{+w}{ }\PYG{p}{(}\PYG{k}{struct}\PYG{+w}{ }\PYG{n+nc}{sockaddr}\PYG{+w}{ }\PYG{o}{*}\PYG{p}{)}\PYG{o}{\PYGZam{}}\PYG{n}{addr}\PYG{p}{,}\PYG{+w}{ }\PYG{k}{sizeof}\PYG{p}{(}\PYG{n}{addr}\PYG{p}{))}\PYG{+w}{ }\PYG{o}{\PYGZlt{}}\PYG{+w}{ }\PYG{l+m+mi}{0}\PYG{p}{)}\PYG{+w}{ }\PYG{p}{\PYGZob{}}
\PYG{+w}{        }\PYG{n}{printf}\PYG{p}{(}\PYG{l+s}{\PYGZdq{}SKIP: connect failed: \PYGZpc{}s}\PYG{l+s+se}{\PYGZbs{}n}\PYG{l+s}{\PYGZdq{}}\PYG{p}{,}\PYG{+w}{ }\PYG{n}{strerror}\PYG{p}{(}\PYG{n}{errno}\PYG{p}{));}
\PYG{+w}{        }\PYG{n}{close}\PYG{p}{(}\PYG{n}{cli}\PYG{p}{);}
\PYG{+w}{        }\PYG{n}{close}\PYG{p}{(}\PYG{n}{srv}\PYG{p}{);}
\PYG{+w}{        }\PYG{k}{return}\PYG{+w}{ }\PYG{l+m+mi}{1}\PYG{p}{;}
\PYG{+w}{    }\PYG{p}{\PYGZcb{}}

\PYG{+w}{    }\PYG{n}{errno}\PYG{+w}{ }\PYG{o}{=}\PYG{+w}{ }\PYG{l+m+mi}{0}\PYG{p}{;}
\PYG{+w}{    }\PYG{k+kt}{int}\PYG{+w}{ }\PYG{n}{ret}\PYG{+w}{ }\PYG{o}{=}\PYG{+w}{ }\PYG{n}{accept4}\PYG{p}{(}\PYG{n}{srv}\PYG{p}{,}\PYG{+w}{ }\PYG{n+nb}{NULL}\PYG{p}{,}\PYG{+w}{ }\PYG{n+nb}{NULL}\PYG{p}{,}\PYG{+w}{ }\PYG{l+m+mh}{0x1}\PYG{p}{);}
\PYG{+w}{    }\PYG{k}{if}\PYG{+w}{ }\PYG{p}{(}\PYG{n}{ret}\PYG{+w}{ }\PYG{o}{==}\PYG{+w}{ }\PYG{l+m+mi}{\PYGZhy{}1}\PYG{+w}{ }\PYG{o}{\PYGZam{}\PYGZam{}}\PYG{+w}{ }\PYG{n}{errno}\PYG{+w}{ }\PYG{o}{==}\PYG{+w}{ }\PYG{n}{EINVAL}\PYG{p}{)}\PYG{+w}{ }\PYG{p}{\PYGZob{}}
\PYG{+w}{        }\PYG{n}{printf}\PYG{p}{(}\PYG{l+s}{\PYGZdq{}VERDICT: LINUX behavior \PYGZhy{}\PYGZhy{}\PYGZhy{} \PYGZdq{}}
\PYG{+w}{               }\PYG{l+s}{\PYGZdq{}accept4(flags=0x1) returns EINVAL for invalid flags}\PYG{l+s+se}{\PYGZbs{}n}\PYG{l+s}{\PYGZdq{}}\PYG{p}{);}
\PYG{+w}{    }\PYG{p}{\PYGZcb{}}\PYG{+w}{ }\PYG{k}{else}\PYG{+w}{ }\PYG{k}{if}\PYG{+w}{ }\PYG{p}{(}\PYG{n}{ret}\PYG{+w}{ }\PYG{o}{\PYGZgt{}=}\PYG{+w}{ }\PYG{l+m+mi}{0}\PYG{p}{)}\PYG{+w}{ }\PYG{p}{\PYGZob{}}
\PYG{+w}{        }\PYG{n}{printf}\PYG{p}{(}\PYG{l+s}{\PYGZdq{}VERDICT: ASTERINAS behavior \PYGZhy{}\PYGZhy{}\PYGZhy{} \PYGZdq{}}
\PYG{+w}{               }\PYG{l+s}{\PYGZdq{}accept4(flags=0x1) succeeds \PYGZdq{}}
\PYG{+w}{               }\PYG{l+s}{\PYGZdq{}(silently ignores invalid flags), fd=\PYGZpc{}d}\PYG{l+s+se}{\PYGZbs{}n}\PYG{l+s}{\PYGZdq{}}\PYG{p}{,}\PYG{+w}{ }\PYG{n}{ret}\PYG{p}{);}
\PYG{+w}{        }\PYG{n}{close}\PYG{p}{(}\PYG{n}{ret}\PYG{p}{);}
\PYG{+w}{    }\PYG{p}{\PYGZcb{}}\PYG{+w}{ }\PYG{k}{else}\PYG{+w}{ }\PYG{p}{\PYGZob{}}
\PYG{+w}{        }\PYG{n}{printf}\PYG{p}{(}\PYG{l+s}{\PYGZdq{}VERDICT: UNKNOWN \PYGZhy{}\PYGZhy{}\PYGZhy{} \PYGZdq{}}
\PYG{+w}{               }\PYG{l+s}{\PYGZdq{}accept4(flags=0x1) returned \PYGZpc{}d, errno=\PYGZpc{}d (\PYGZpc{}s)}\PYG{l+s+se}{\PYGZbs{}n}\PYG{l+s}{\PYGZdq{}}\PYG{p}{,}
\PYG{+w}{               }\PYG{n}{ret}\PYG{p}{,}\PYG{+w}{ }\PYG{n}{errno}\PYG{p}{,}\PYG{+w}{ }\PYG{n}{strerror}\PYG{p}{(}\PYG{n}{errno}\PYG{p}{));}
\PYG{+w}{    }\PYG{p}{\PYGZcb{}}

\PYG{+w}{    }\PYG{n}{close}\PYG{p}{(}\PYG{n}{cli}\PYG{p}{);}
\PYG{+w}{    }\PYG{n}{close}\PYG{p}{(}\PYG{n}{srv}\PYG{p}{);}
\PYG{+w}{    }\PYG{k}{return}\PYG{+w}{ }\PYG{l+m+mi}{0}\PYG{p}{;}
\PYG{p}{\PYGZcb{}}
\end{Verbatim}
\end{listing*}

\begin{listing*}[tb]
\caption{Inputs and output of each independent specification-generation invocation.}
\label{code:prompt-draft-specs}
\begin{Verbatim}[breakanywhere]
Target: one syscall and one implementation
Shared input: behavioral claim schema

Linux invocation
  Evidence: syscall manual page and Linux source
  Output:   Linux behavioral specification

Asterinas invocation
  Evidence: Asterinas syscall implementation and its helpers
  Output:   Asterinas behavioral specification

Each entry records an identifier, category, condition,
expected outcome, and initial (unvalidated) status.
\end{Verbatim}
\end{listing*}

\begin{listing*}[tb]
\caption{
  Prompt template for synthesizing and compiling Linux behavioral probes.
}
\label{code:prompt-linux-poc}
\begin{Verbatim}[breakanywhere]
\PYG{g+gh}{\PYGZsh{} Syscall Compatibility Audit: Generate and Compile Linux PoCs}

Generate Linux PoCs for \PYG{l+s+sb}{`\PYGZob{}syscall\PYGZcb{}`} one file at a time, and compile each file before moving to the next one. The Linux spec is appended below.

You may use \PYG{l+s+sb}{`Read`}, \PYG{l+s+sb}{`Write`}, and \PYG{l+s+sb}{`Bash`} only for creating and statically compiling PoCs in this directory:

\PYG{l+s+sb}{`\PYGZob{}output\PYGZus{}dir\PYGZcb{}`}

Do not modify files outside that directory. \PYG{g+gs}{**NEVER execute a generated PoC binary on the host.**} Bash is available for \PYG{l+s+sb}{`gcc`} compilation and inspection only. Runtime validation is performed later by the orchestrator inside Docker.

\PYG{g+gu}{\PYGZsh{}\PYGZsh{} Required loop for every PoC}

For each group of closely related, non\PYGZhy{}trivial spec claims:

\PYG{k}{1.} Choose a small, descriptive filename ending in \PYG{l+s+sb}{`.c`} under \PYG{l+s+sb}{`\PYGZob{}output\PYGZus{}dir\PYGZcb{}`}.
\PYG{k}{2.} Write one self\PYGZhy{}contained C source file. Prefer combining related checks so the total number of files stays manageable.
\PYG{k}{3.} If a required precondition cannot be established, print \PYG{l+s+sb}{`SKIP: \PYGZlt{}id\PYGZgt{} \PYGZhy{}\PYGZhy{} \PYGZlt{}reason\PYGZgt{}`} and leave that claim untested in this run. Otherwise, compare the observed and expected outcomes. Print \PYG{l+s+sb}{`PASS: \PYGZlt{}id\PYGZgt{} \PYGZhy{}\PYGZhy{} \PYGZlt{}description\PYGZgt{}`} if they agree, or \PYG{l+s+sb}{`FAIL: \PYGZlt{}id\PYGZgt{} \PYGZhy{}\PYGZhy{} expected \PYGZlt{}X\PYGZgt{}, got \PYGZlt{}Y\PYGZgt{}`} if they differ.
\PYG{k}{4.} Compile that one source immediately, before generating another source:

   \PYG{l+s+sb}{`gcc \PYGZhy{}static \PYGZhy{}Wall \PYGZhy{}o \PYGZob{}output\PYGZus{}dir\PYGZcb{}/\PYGZlt{}name\PYGZgt{} \PYGZob{}output\PYGZus{}dir\PYGZcb{}/\PYGZlt{}name\PYGZgt{}.c`}

\PYG{k}{5.} If compilation fails, read the diagnostics, repair the same source, and compile it again. Continue until it compiles successfully or abandon that candidate.
\PYG{k}{6.} Only after the current file compiles successfully may you generate the next file.
\PYG{k}{7.} Never run \PYG{l+s+sb}{`\PYGZob{}output\PYGZus{}dir\PYGZcb{}/\PYGZlt{}name\PYGZgt{}`} or any other generated binary on the host.

Cover the important parameter constraints, flags, error conditions, side effects, and boundary behavior in the Linux spec. Avoid tests that are unsafe, require unavailable hardware, or cannot terminate deterministically. Potentially blocking syscalls must use nonblocking setup, timeouts, or a prepared peer.

PoCs must:

\PYG{k}{\PYGZhy{}}\PYG{+w}{ }define \PYG{l+s+sb}{`\PYGZus{}GNU\PYGZus{}SOURCE`} before headers when required;
\PYG{k}{\PYGZhy{}}\PYG{+w}{ }include all required headers;
\PYG{k}{\PYGZhy{}}\PYG{+w}{ }use static\PYGZhy{}libc\PYGZhy{}compatible APIs;
\PYG{k}{\PYGZhy{}}\PYG{+w}{ }clean up mappings, files, descriptors, processes, and temporary paths;
\PYG{k}{\PYGZhy{}}\PYG{+w}{ }return normally after printing results;
\PYG{k}{\PYGZhy{}}\PYG{+w}{ }avoid external dependencies beyond libc;
\PYG{k}{\PYGZhy{}}\PYG{+w}{ }never invoke shell commands or other test programs at runtime.

\PYG{g+gu}{\PYGZsh{}\PYGZsh{} Completion}

After all candidates have been processed, use the available tools to confirm that every retained \PYG{l+s+sb}{`.c`} file has a successfully compiled sibling binary in \PYG{l+s+sb}{`\PYGZob{}output\PYGZus{}dir\PYGZcb{}`}. Remove failed or abandoned candidates from the directory. The files on disk are the only output consumed by the orchestrator; do not return source contents or a manifest.

\PYG{g+gu}{\PYGZsh{}\PYGZsh{} Linux spec}

\PYGZob{}linux\PYGZus{}spec\PYGZcb{}
\end{Verbatim}
\end{listing*}

\begin{listing*}[tb]
\caption{
  Prompt template for refining specification claims from execution logs.
}
\label{code:prompt-fix-spec}
\begin{Verbatim}[breakanywhere]
\PYG{g+gh}{\PYGZsh{} Syscall Compatibility Audit: Update Spec from PoC Results}

\PYG{g+gs}{**PRE\PYGZhy{}EXECUTED: Steps 4a\PYGZhy{}4b (compile and run PoCs) have already been completed. The original spec and PoC logs are appended below. Your ONLY task is Steps 4c \PYGZam{} 5: interpret the results and directly update the target YAML file. Do not describe what you are doing or ask for approval.**}

Update the \PYG{l+s+sb}{`\PYGZob{}syscall\PYGZcb{}`} YAML spec based on PoC results. Directly edit \PYG{l+s+sb}{`\PYGZob{}output\PYGZus{}path\PYGZcb{}`} using the available Read and Write tools. Do not modify any other file. After editing, use Bash to parse and validate the target YAML. Repair it if validation fails. The file on disk is the only output consumed by the orchestrator; do not return its contents or a structured result.

\PYG{g+gu}{\PYGZsh{}\PYGZsh{} Step 4c: Interpret results}

\PYG{k}{\PYGZhy{}}\PYG{+w}{ }PASS: Keep the condition and outcome supported by the observation.
\PYG{k}{\PYGZhy{}}\PYG{+w}{ }FAIL: Use the observed outcome under the tested condition to revise the claim.
\PYG{k}{\PYGZhy{}}\PYG{+w}{ }SKIP: Leave the entry unchanged. This check supplied no evidence about its outcome.

\PYG{g+gu}{\PYGZsh{}\PYGZsh{} Step 5: Update specs based on PoC results}

Set \PYG{l+s+sb}{`modified: true`} only when you correct the behavior of an existing entry. If the log reveals a previously unrecorded behavior, add a new claim. Record any discrepancy with the man page in a \PYG{l+s+sb}{`note`}.

Set \PYG{l+s+sb}{`verified: true`} only when a valid observation establishes the claim\PYGZsq{}s current condition and supports its stated outcome. Apply this rule to revised and new claims too.

If the log does not establish a new or revised condition or outcome, leave the claim unverified and clear any verification flag inherited from earlier wording. The framework retests the claim if a refinement attempt remains. Only verified claims proceed to alignment.

For example, success with one flag value supports a claim about that value. A revision covering additional values still needs evidence for those values.

Use the same schema as the original spec. Do not return the YAML content; write it directly to the target path.

\PYG{g+gu}{\PYGZsh{}\PYGZsh{} Original spec}

\PYGZob{}spec\PYGZcb{}

\PYG{g+gu}{\PYGZsh{}\PYGZsh{} PoC logs}

\PYGZob{}logs\PYGZcb{}
\end{Verbatim}
\end{listing*}

\begin{listing*}[tb]
\caption{
  Prompt template for synthesizing probes that validate candidate semantic
  differences across Linux and Asterinas.
}
\label{code:prompt-diff-poc}
\begin{Verbatim}[breakanywhere]
\PYG{g+gh}{\PYGZsh{} Generate and Compile Asterinas Diff PoCs}

Use the available Read, Write, and Bash tools to generate probes for candidate differences in \PYG{l+s+sb}{`\PYGZob{}syscall\PYGZcb{}`} directly under:

\PYG{l+s+sb}{`\PYGZob{}output\PYGZus{}dir\PYGZcb{}`}

Generate one \PYG{l+s+sb}{`diff\PYGZus{}\PYGZlt{}name\PYGZgt{}.c`} at a time. Each file must test one candidate difference from the diff, be deterministic and bounded, and print a final line on every path:

\PYG{k}{\PYGZhy{}}\PYG{+w}{ }\PYG{l+s+sb}{`VERDICT: LINUX behavior \PYGZhy{}\PYGZhy{} \PYGZlt{}description\PYGZgt{}`}
\PYG{k}{\PYGZhy{}}\PYG{+w}{ }\PYG{l+s+sb}{`VERDICT: ASTERINAS behavior \PYGZhy{}\PYGZhy{} \PYGZlt{}description\PYGZgt{}`}

After writing each file, immediately compile it before starting another:

\PYG{l+s+sb}{`gcc \PYGZhy{}static \PYGZhy{}Wall \PYGZhy{}o \PYGZob{}output\PYGZus{}dir\PYGZcb{}/diff\PYGZus{}\PYGZlt{}name\PYGZgt{} \PYGZob{}output\PYGZus{}dir\PYGZcb{}/diff\PYGZus{}\PYGZlt{}name\PYGZgt{}.c`}

If compilation fails, directly repair the same file and compile again. Never execute a generated binary on the host. Do not modify files outside \PYG{l+s+sb}{`\PYGZob{}output\PYGZus{}dir\PYGZcb{}`}.

After generation, use the available tools to confirm that every retained \PYG{l+s+sb}{`.c`} file has a successfully compiled sibling binary in \PYG{l+s+sb}{`\PYGZob{}output\PYGZus{}dir\PYGZcb{}`}. Remove failed or abandoned candidates from the directory. The files on disk are the only output consumed by the orchestrator; do not return source contents or a manifest.

\PYG{g+gu}{\PYGZsh{}\PYGZsh{} Diff YAML}

\PYGZob{}diff\PYGZcb{}
\end{Verbatim}
\end{listing*}

\end{document}